\pdfoutput=1
\documentclass[11pt,a4paper]{article}

\usepackage[T1]{fontenc}
\usepackage[american]{babel}
\usepackage{amsmath}
\usepackage{amssymb}
\usepackage{bm}
\usepackage{booktabs}
\usepackage{multirow}
\usepackage{graphicx}
\usepackage{xcolor}
\usepackage{float}
\usepackage{caption}
\usepackage{etoolbox}
\usepackage{colortbl}
\usepackage[a4paper,left=2.2cm,right=2.2cm,top=2.5cm,bottom=2.5cm]{geometry}
\usepackage{sectsty}\allsectionsfont{\raggedright}
\AtBeginEnvironment{table}{\setlength{\topsep}{0pt}\setlength{\partopsep}{0pt}}
\AtBeginEnvironment{figure}{\setlength{\topsep}{0pt}\setlength{\partopsep}{0pt}}

\usepackage[round,authoryear]{natbib}
\definecolor{linkblue}{RGB}{0,51,128}
\usepackage[colorlinks=true,linkcolor=linkblue,citecolor=linkblue,urlcolor=linkblue]{hyperref}
\hypersetup{pdftitle={Forecasting Electricity Prices via a Smooth Transition Regression Model},pdfauthor={Sven Hellbusch, Timo Adam, Maren Diane Schmeck}}
\usepackage[capitalise,nameinlink]{cleveref}

\begin{document}

\title{Forecasting Electricity Prices via a Smooth Transition Regression Model}
\author{Sven Hellbusch\thanks{Corresponding author.} \qquad Timo Adam \qquad Maren Diane Schmeck\\[1ex]
  \normalsize Bielefeld University, Bielefeld, Germany\\[0.5ex]
  {\small\parbox{0.9\textwidth}{\centering\texttt{sven.hellbusch@uni-bielefeld.de}, \texttt{timo.adam@uni-bielefeld.de}, \texttt{maren.schmeck@uni-bielefeld.de}}}}
\date{Preprint, December 22, 2026}

\maketitle

\begin{abstract}
Rising renewable penetration makes day-ahead electricity prices depend nonlinearly on residual load and fuel costs. 
Linear models miss these effects, while flexible machine-learning models offer little economic transparency. 
We propose a Logistic Smooth Transition Regression (LSTR) model for hourly German day-ahead prices that combines competitive forecasting accuracy with structural interpretability. 
The model uses only market fundamentals, and its coefficients vary smoothly as functions of observable state variables, yielding regime-dependent price formation.
Using the sequential linearity tests of Teräsvirta, we identify residual load as the primary transition variable and select a logistic transition function. 
A second transition based on natural gas prices captures additional nonlinear structure. 
The resulting model distinguishes between a base regime, a quantity-stress regime associated with high residual load, and a fuel-cost-stress regime in which both residual load and gas prices are elevated. 
We estimate the model using German day-ahead data and evaluate its out-of-sample forecasting performance against established benchmarks. 
The LSTR model achieves predictive accuracy comparable to that of leading forecasting benchmarks, while offering a substantially richer characterization of the underlying price formation process.
A key advantage of the approach lies in its interpretability, allowing us to quantify marginal effects of market fundamentals in different regimes and to derive an implied merit order curve without any information on the generation fleet or auction bids.
\end{abstract}

\par

\section{Introduction}
\label{sec:introduction}

With political, societal and academic pressure to decarbonize every economic sector \citep{Clarke2022}, the electricity sector is key to achieving climate neutrality \citep{Williams2012}.
This leads to a rapid increase in renewable generation, which introduces new weather- and time-dependent nonlinearities into the electricity price formation process.
Hence, there is a growing need for policymakers, regulators and other stakeholders to understand the underlying market dynamics in rapidly changing market conditions.
Still, the main objective in the electricity price forecasting (EPF) literature is to achieve the highest possible accuracy in the forecasts, measured by some metric \citep{GurtlerPaulsen2018}.
It is therefore no surprise that most models in the literature focus solely on accuracy, and that interpretability is often an afterthought.
Adding an interpretability objective in the model design process may lead to a trade-off between accuracy and interpretability \citep{Tschora2022,Murdoch2019}.
Standard linear models are not well suited to capture these new nonlinearities, while more flexible machine learning approaches often lack economic transparency \citep{Rudin2019}.
This is the trade-off that we want to actively work against in this paper, by proposing a model to forecast day-ahead electricity prices in the German market (DE-LU bidding zone) that is both accurate and interpretable.
The model we propose is a Logistic Smooth Transition Regression (LSTR) model that solely uses market fundamentals as information to forecast the day-ahead prices.
Our model has a nested structure with two transitions, which allows us to capture the nonlinearities in the price formation process.

The main contribution of this paper is the development of a completely fundamentals-based Smooth Transition Regression (STR) model to forecast day-ahead electricity prices in the German market that is both accurate and interpretable.
We show that our proposed model is able to compete well with established benchmarks in terms of forecasting accuracy.
With the interpretation of the model coefficients, we are able to quantify the marginal effects of load, renewable generation and fuel prices on the electricity price, depending on the market state and time of the day.
Also, we are able to estimate an approximation of the merit order curve, without using any information on the generation fleet, installed capacity or auction bids, but only using market fundamentals that are observable before the day-ahead auction.
Overall, the results demonstrate that incorporating economically motivated transition structures within a STR framework provides a tractable way to model nonlinearities in electricity prices with competitive forecasting accuracy while increasing interpretability, making the approach particularly suitable for applications that require both accurate forecasts and structural insights.

A recent example of an interpretable approach is the data-driven merit order model of \citet{GhelasiZiel2026} for German day-ahead prices.
While their model estimates the supply curve explicitly, we derive an implied merit order from a regime-dependent regression on market fundamentals.
Regarding our framework, the idea of combining linear regressions with a smooth transition function goes back to a paper by \citet{BaconWatts1971}.
The framework for this model type was further developed by Teräsvirta and co-authors starting with \citet{Luukkonen1988} and continued in multiple works in the 1990s and early 2000s \citep{terasvirtaSpecificationEstimationEvaluation1994, eitrheim1996testing, Terasvirta1998}, where they solved various issues related to the specification and estimation of such models.
In the EPF literature, there are a few papers that apply the STR framework.
One early application is \citet{Robinson2000}, who fits a Smooth Transition Autoregressive (STAR) model to electricity pool prices in England and Wales and compares it to a linear model.
He only uses price lags as information, and does not use market fundamentals.
\citet{Robinson2000} also states that price forecasting with models of the STAR type could be a possible new research direction, but he does not pursue this idea further in his paper.
\citet{ChenBunn2010} also apply the STR framework for EPF in the UK market, but in addition to price lags, they also use some market fundamental information, like CO$_2$ prices, reserve margins, market concentration and others.
They restrict their model to a single transition with a logistic transition function, and explicitly state that using multiple transition variables could be a possible extension of their work, or future research direction.
They also only test their model on three of 48 half-hour periods, on a three-month test period, against a single linear regression benchmark, but they use differing transition variables on their three test half-hours and give some interpretation of the model coefficients and regimes.
Other papers that apply the STR framework to EPF following these two early papers are \citet{Gonzalez2012}, \citet{ChenBunn2014} and \citet{GrossiNan2015}.
All these papers use some autoregressive inputs, like price lags, and do not build an STR model with more than one transition.

All of these studies include lagged prices as regressors and use only a single transition.
In contrast, we propose, to the best of our knowledge, the first STR model for EPF that relies solely on market fundamentals and combines multiple transitions in a nested structure designed for interpretability.

The rest of the paper is structured as follows: \Cref{sec:model} gives an overview of our model, \Cref{sec:data} describes the data, and \Cref{sec:modelconstruction} details the model construction.
Afterwards, \Cref{sec:estimation} describes the estimation procedure and \Cref{sec:results} presents the results of the forecasting evaluation and the interpretation of the coefficients and regimes.
\Cref{sec:conclusion} concludes the paper with a discussion of limitations, implications and ideas for further research.

\section{Model}
\label{sec:model}

The proposed model is a nested STR model with a logistic transition function and two transitions.
This section gives an overview of our model here; the data, the model construction and the estimation procedure are described in \Cref{sec:data}, \Cref{sec:modelconstruction} and \Cref{sec:estimation}.
For delivery hour $h$ of the day $d$, the model is given by the following equation and the regressors $\mathbf{x}_{d,h}$ are listed in \Cref{Table:Regressors}.

\begin{equation}\label{Equation:FinalLSTRRegressionFunction}
      p_{d,h} = \mathbf{x}_{d,h}\beta_0 + G_1(z_{1,d,h})\,\mathbf{x}_{d,h}\beta_1
        + G_2(z_{2,d})\,G_1(z_{1,d,h})\,\mathbf{x}_{d,h}\beta_2 + \varepsilon_{d,h},
\end{equation}

where $p_{d,h}$ is the day-ahead price, $\mathbf{x}_{d,h}$ is the vector of regressors, $\beta_0$, $\beta_1$ and $\beta_2$ are the vectors of coefficients, $G_1$ and $G_2$ are the transition functions, $z_{1,d,h}$ and $z_{2,d}$ are the transition variables, and $\varepsilon_{d,h}$ is the error term.
\begin{table}[H]
\begin{center}
\normalfont\upshape\captionof{table}{Regressors and transition variables of the model.}\label{Table:Regressors}
\end{center}
{\normalfont\upshape\color{black}
\begin{center}
\small
\begin{tabular}{l p{0.7\linewidth}}
\toprule
Symbol & Description \\
\midrule
\multicolumn{2}{l}{\textit{Regressors $\mathbf{x}$}} \\
$1$ & Constant \\
$\text{LoadDA}_{d,h}$ & Day-ahead load forecast \\
$\text{SolarDA}_{d,h}$ & Day-ahead solar generation forecast \\
$\text{WindOfDA}_{d,h}$ & Day-ahead wind offshore generation forecast \\
$\text{WindOnDA}_{d,h}$ & Day-ahead wind onshore generation forecast \\
$\Delta_1\text{RL}_{d,h}$ & Change of the day-ahead residual load forecast over the previous hour, $\text{RLDA}_{d,h}-\text{RLDA}_{d,h-1}$ \\
$\Delta_2\text{RL}_{d,h}$ & Change of the day-ahead residual load forecast over the previous two hours, $\text{RLDA}_{d,h}-\text{RLDA}_{d,h-2}$ \\
$\text{GasAdj}_{d-2}$ & CO$_2$-adjusted TTF front-month gas price, day $d-2$ \\
$\text{CoalAdj}_{d-2}$ & CO$_2$-adjusted API2 front-month coal price, day $d-2$ \\
$\text{WorkDay}_d$ & 1 on Monday--Friday except German public holidays \\
$\text{SeasonSin}_d$ & $\sin(2\pi\, \mathrm{doy}/T)$, $T = 365$ or $366$ \\
$\text{SeasonCos}_d$ & $\cos(2\pi\, \mathrm{doy}/T)$ \\
\midrule
\multicolumn{2}{l}{\textit{Transition variables}} \\
$z_1 = \text{RLDA}_{d,h}$ & Day-ahead residual load forecast: $\text{LoadDA}_{d,h} - \text{SolarDA}_{d,h} - \text{WindOfDA}_{d,h} - \text{WindOnDA}_{d,h}$ \\
$z_2 = \text{GasAdj}_{d-2}$ & CO$_2$-adjusted gas price (also a regressor) \\
\bottomrule
\end{tabular}
\end{center}
}
\end{table}

A STR model as proposed here is a nonlinear regression model, where the effective coefficients
\begin{equation}
  \beta_{\text{eff},d,h} := \beta_0 + G_1(z_{1,d,h})\beta_1 + G_2(z_{2,d})G_1(z_{1,d,h})\beta_2
\end{equation}
of the regressors $\mathbf{x}$ vary smoothly depending on the value of the transition variables $\mathbf{z}$, here $\mathbf{z}=(z_1, z_2)$.
Thus, the model exhibits different regimes, where the attained regime of one observation is determined by the value of $\mathbf{z}$.
The first transition is driven by the transition variable $z_1$, the residual load (RL), which captures the quantity stress in the market.
The residual load is defined as the difference between the total load and the sum of solar and wind generation, thus it captures the part of the net load that needs to be met and fulfilled by conventional power plants.
The second transition is driven by the transition variable $z_2$, the CO$_2$-adjusted natural gas price, which captures fuel cost stress.
We adjust the natural gas price by the emission costs that occur (\Cref{app:co2adj}) when burning it to produce electricity, to more accurately approximate the marginal costs of gas-fired power plants.

The transition functions $G_1$ and $G_2$ are logistic functions, which are defined as follows:
\begin{equation}
  G_i(z_i; \gamma_i, c_i) := \frac{1}{1 + \exp(-\gamma_i (z_i - c_i))}, \quad i = 1, 2.
\end{equation}

\begin{figure}[H]
  \begin{center}
  \normalfont\upshape\captionof{figure}{\textbf{Schematic representation of the merit order and the regimes.} The three regimes of our model are shown as areas on different segments of the merit order curve.}\label{Figure:StylizedMeritOrder}
  \end{center}
  {\normalfont\upshape\color{black}
  \begin{center}
  \includegraphics[width=\linewidth]{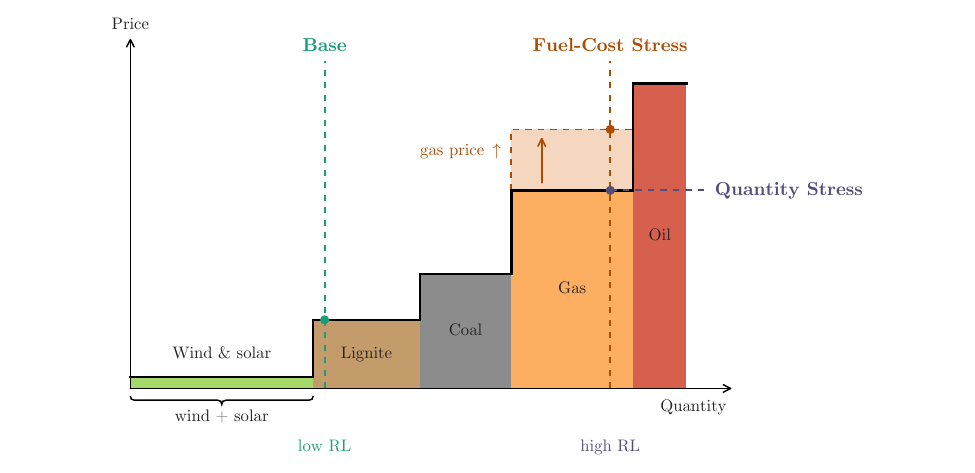} %
  \end{center}
  }
  \end{figure}

We made the decision to create a nested structure for the second transition to eliminate an economically implausible regime, as the gas price should not have any effect on the electricity price when the residual load is low, as the gas-fired power plants cannot be price-setting in that case.
This decision is based on the merit order principle and justified in more detail in \Cref{sec:additive-nested}.
The nested structure of the model leads to three economically interpretable regimes, which are described in \Cref{Table:Regimes} and shown in \Cref{Figure:StylizedMeritOrder}.

\begin{table}[H]
\begin{center}
\normalfont\upshape\captionof{table}{\textbf{The three regimes of the nested model.}}\label{Table:Regimes}
\end{center}
{\normalfont\upshape\color{black}
\begin{center}
  \begin{tabular}{clccl}

    \toprule
    \# & Regime & $G_1$ & $G_2$ & Interpretation \\
    \midrule
    1 & Base             & $\approx 0$ & --- & Renewables dominate \\
    2 & Quantity Stress   & $\approx 1$ & $\approx 0$ & conventional plants marginal \\
    3 & Fuel-Cost Stress  & $\approx 1$ & $\approx 1$ & gas plants price-setting \\
    \bottomrule
  \end{tabular}
\end{center}
}
\end{table}

The base regime is active when the residual load is low, i.e.\ renewable generation is high and conventional power plants are not price-setting, hence we are on the left, flat part of the merit order curve.
With higher residual load, due to lower renewable generation or higher load, conventional fossil power plants become price setting, which is captured by the quantity-stress regime.
Here, we are on the right, steep part of the merit order curve.
Finally when residual load and fuel prices --- represented by the CO$_2$-adjusted natural gas price --- are high simultaneously, we are in the fuel-cost-stress regime, which, compared to the quantity-stress regime, does not change the position on the merit order curve, but rather changes (increases) the slope of the merit order curve.

\section{Data}
\label{sec:data}

This section describes the data used in this paper and fills the variables that we described in \Cref{sec:model} with data.
We first state the data sources, afterwards we describe the processing steps that were applied to the data, and finally we provide a summary of the used data together with some additional insights on the gas price data.
The data used in this paper consists of ENTSO-E (European Network of Transmission System Operators for Electricity) market data \citep{entso-eENTSOETransparencyPlatform}, data on fuel and emission certificate prices obtained from LSEG (London Stock Exchange Group) \citep{LSEGWorkspace}, as well as currency exchange rates from the ECB (European Central Bank) \citep{ECBEURUSD}.
\Cref{Table:DataOverview} provides an overview of the data.
Concerning the fundamental market data, like load and renewable generation, we use the day-ahead forecasts that are published by ENTSO-E on their Transparency Platform.
We do not use the realized values for model training, but rather the forecasts because the models produce worse results when using realized values for training and forecasts only for testing.
Of course, these load and generation forecasts provided by ENTSO-E can be replaced by values from other forecasting methods, which may lead to a more realistic evaluation of the model's performance, but that would be outside the scope of this paper.
We sampled the data from October 2018 to December 2025 and aggregated everything to an hourly resolution, which was the granularity of the day-ahead auction until September 2025.
After that, the auction is held at a 15-minute granularity \citep{singleday-aheadcouplingsdac15MinuteMTUSDAC2025}.
We discuss the difference between hourly and 15-minute granularity in the limitations section of the paper \Cref{sec:conclusion}, but keep our model on the hourly timescale throughout the whole dataset.

As conventional generators do not just pay the fuel price, but also the associated CO$_2$ emission costs, which therefore have an impact on their marginal prices, we combined the fuel prices with their emission costs, giving us two time series of fuel prices adjusted with the respective CO$_2$ emission price of burning said fuel to produce electricity.
For more information on the computation of the adjusted fuel prices, see \Cref{app:co2adj}.
The data is preprocessed to fill missing values, combine the different data sources, and create additional features as needed by the different models.
Continuous features are normalized to have zero mean and unit variance, which has no big effect on the accuracy of the models, but allows us to compare the magnitude of the coefficients across different features more easily.
The final dataset is used to train and evaluate the models, where we use a rolling window approach and test the models on the years 2023, 2024 and 2025, with the years before the current test day being used for training.

\begin{table}[H]
\begin{center}
\normalfont\upshape\captionof{table}{\textbf{Dataset overview.}}\label{Table:DataOverview}
\end{center}
{\normalfont\upshape\color{black}
\begin{center}
\small
\resizebox{\linewidth}{!}{\begin{tabular}{llllrrrrrr}
\toprule
Variable & Source & Unit & Resolution & $N$ & Mean & SD & Min & Median & Max \\
\midrule
\multicolumn{10}{l}{\textit{Market data (ENTSO-E)}} \\
Day-ahead price (SDAC) & ENTSO-E & EUR/MWh & 1 h (15 min from 10/2025) $\to$ 1 h & 61{,}248 h & 94.9 & 93.8 & $-$500.0 & 74.2 & 936.3 \\
Load forecast & ENTSO-E & GW & 15 min $\to$ 1 h & 61{,}248 h & 54.7 & 9.2 & 30.9 & 54.5 & 78.2 \\
Solar generation forecast & ENTSO-E & GW & 15 min $\to$ 1 h & 61{,}248 h & 6.3 & 9.7 & 0.0 & 0.2 & 50.9 \\
Wind onshore generation forecast & ENTSO-E & GW & 15 min $\to$ 1 h & 61{,}248 h & 11.8 & 9.4 & 0.2 & 9.1 & 46.8 \\
Wind offshore generation forecast & ENTSO-E & GW & 15 min $\to$ 1 h & 61{,}248 h & 2.9 & 1.9 & 0.0 & 2.7 & 6.8 \\
\midrule
\multicolumn{10}{l}{\textit{Fuel and emission prices}} \\
TTF natural gas front-month & LSEG & EUR/MWh$_{\text{th}}$ & daily & 1{,}792 d & 45.1 & 44.8 & 3.6 & 32.8 & 311.0 \\
API2 coal front-month & LSEG & USD/t & daily & 986 d & 108.3 & 79.3 & 38.7 & 73.8 & 462.0 \\
EUA front-month & LSEG & EUR/t$_{\text{CO}_2}$ & daily & 1{,}780 d & 58.2 & 24.0 & 15.2 & 66.5 & 97.6 \\
EUR/USD reference rate & ECB & USD per EUR & daily & 1{,}790 d & 1.113 & 0.054 & 0.957 & 1.108 & 1.234 \\
\midrule
\multicolumn{10}{l}{\textit{Derived variables}} \\
Residual load forecast $z_1$ & own calculation & GW & 1 h & 61{,}248 h & 33.7 & 13.3 & $-$13.6 & 34.6 & 70.9 \\
CO$_2$-adjusted gas price $z_2$ & own calculation & EUR/MWh$_{\text{th}}$ & daily & 2{,}552 d & 56.6 & 47.1 & 7.9 & 47.4 & 329.0 \\
CO$_2$-adjusted coal price & own calculation & EUR/MWh$_{\text{th}}$ & daily & 2{,}552 d & 35.6 & 17.0 & 11.7 & 37.4 & 90.0 \\
\bottomrule
\end{tabular}}
\end{center}
}
\end{table}

\begin{figure}[H]
  \begin{center}
  \normalfont\upshape\captionof{figure}{\textbf{Natural gas front-month price.} The gas price evolution from 2019 to 2025 shows the impact of the gas crisis.}\label{Figure:GasPrice}
  \end{center}
  {\normalfont\upshape\color{black}
  \begin{center}
  \includegraphics[width=\linewidth]{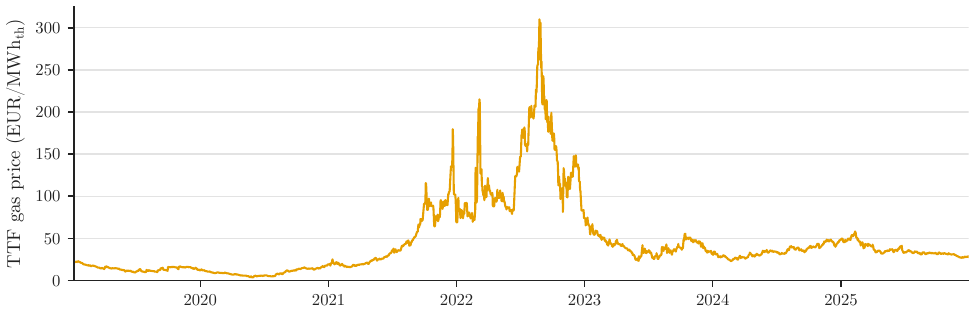}
  \end{center}
  }
  \end{figure}

Since the gas price is one of the transition variables in our model, it is important to note the evolution of the gas price over the years that we are using for our analysis.
\Cref{Figure:GasPrice} shows the natural gas front-month futures price from 2019 to 2025. We can clearly see the impact of the gas crisis between 2021 and 2023, where the gas price level and its volatility increased significantly.

\begin{figure}[H]
  \begin{center}
  \normalfont\upshape\captionof{figure}{\textbf{Training and test hours in the plane of the transition variables.} There are three distinct clouds of gas price observations before, during, and after the gas crisis.}\label{Figure:GasClouds}
  \end{center}
  {\normalfont\upshape\color{black}
  \begin{center}
  \includegraphics[width=\linewidth]{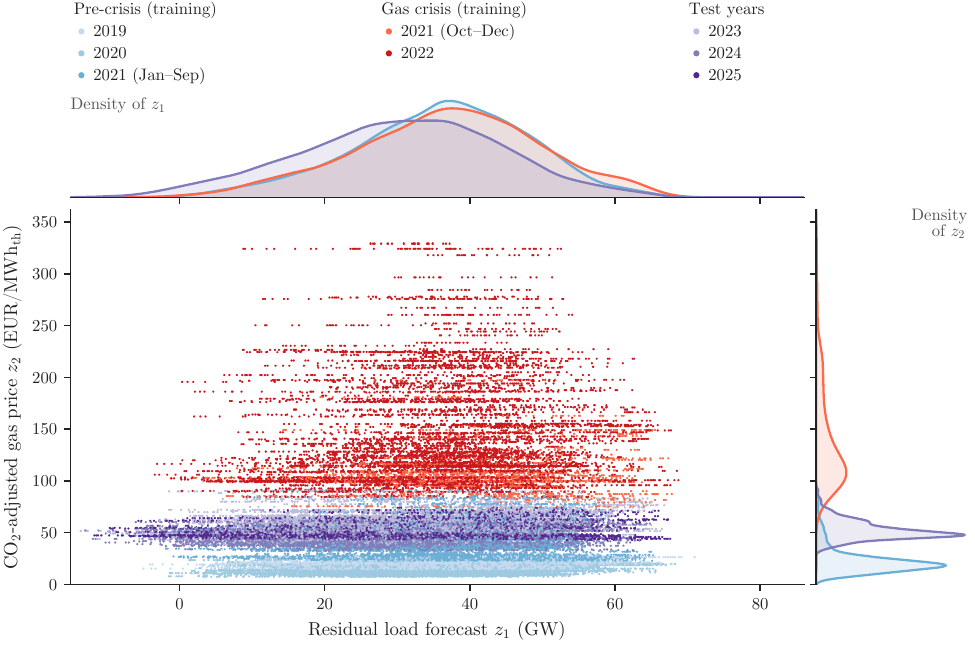}
  \end{center}
  }
  \end{figure}

In \Cref{Figure:GasClouds} we show the data of our two transition variables, the residual load and the CO$_2$-adjusted natural gas price, in a scatter plot, where the color of the points indicates the year of the observation.
We split the data into three periods, 2019 to September 2021 before the gas crisis, October 2021 to December 2022 during the gas crisis, and January 2023 to December 2025 after the gas crisis.
Outside of the scatter plot, we show the data distribution of the two transition variables in each period.
There are many interesting observations to be made from this figure, but the two most relevant ones for our topic are on the one hand that the residual load is apparently decreasing over the years, which is likely due to the increasing renewable generation, and on the other hand that the gas price has very specific and different dynamics in the three periods.
Being at a low price level with low volatility before the gas crisis, the gas price level and its volatility increased significantly during the gas crisis. After the gas crisis, the volatility decreased almost to pre-crisis levels, but the gas price level, even though it decreased as well, remained at a distinctly higher level than before the gas crisis.
In our figure, this is observed in three distinct clouds of observations, which are clearly separated from each other, as well as in the three data densities.

\section{Model Construction}
\label{sec:modelconstruction}

In this section we construct our model by following the approach outlined in the literature \citep{terasvirtaSpecificationEstimationEvaluation1994, eitrheim1996testing} on STR models. The construction begins with the linear Base Model $p_{d,h} = x_{d,h} \beta + \varepsilon_{d,h}$, which serves as a benchmark and starting point for the model construction.
Afterwards, we apply statistical tests to determine if nonlinearities are present, which transition variables to choose, and which transition function is most appropriate.
Finally, we make the modeling decision to eliminate an economically implausible regime by nesting the first transition function into the second transition, which leads to our final three-regime LSTR model.

\subsection{Linear Base Model}
\label{sec:base-model}

The whole motivation of this paper is to maximize the interpretability of the model while maintaining competitive forecasting accuracy compared to established benchmarks.
Therefore, the linear regression model that serves as the Base Model for our LSTR model is specified without any autoregressive price features, but rather with only fundamental market features that are observable at, or rather before, the time of the day-ahead auction.

We use a separate linear regression model for each delivery hour, resulting in 24 models per day, in the following way:

\begin{equation}
\begin{aligned}
        p_{d,h} = &\beta_{\text{const}}
  + \beta_{\text{load}} \text{LoadDA}_{d,h}
  + \beta_{\text{won}} \text{WindOnDA}_{d,h} + \beta_{\text{wof}} \text{WindOfDA}_{d,h} + \beta_{\text{sol}} \text{SolarDA}_{d,h} \\
  &+ \beta_{\Delta_1\text{RL}} \Delta_1\text{RL}_{d,h} + \beta_{\Delta_2\text{RL}} \Delta_2\text{RL}_{d,h}
  + \beta_{\text{gas}} \text{GasAdj}_{d-2} + \beta_{\text{coal}} \text{CoalAdj}_{d-2} \\
  &+ \beta_{\text{wd}} \text{WorkDay}_{d} + \beta_{\sin} \text{SeasonSin}_{d} + \beta_{\cos} \text{SeasonCos}_{d} + \varepsilon_{d,h},
\end{aligned}
\end{equation}

where
\begin{equation}
  \Delta_j\text{RL}_{d,h}:= \text{RLDA}_{d,h} - \text{RLDA}_{d,h-j}, \quad \text{with } \text{RLDA}_{d,0-1}=\text{RLDA}_{d-1,23}.
\end{equation}

The restrictive feature selection is motivated by the $\#\beta$-budget of the nonlinear model that we are building toward when we do not have unlimited years of data to fit the model.
With every added transition the number of parameters and coefficients that need to be estimated increases by $k+2$, where $k$ is the number of regressors plus the intercept.
The Base Model therefore relies on a relatively small number of regressors, which are all economically interpretable.
The day-ahead forecasts for load and renewable energy sources are included to capture the expected supply and demand conditions in the market,
while the recent changes in residual load are included to capture the short-term dynamics of ramping events, which can have a significant impact on prices \citep{Pape2016}.
Model testing shows that including more lags of the residual load does not improve the forecasting accuracy significantly, and therefore only the two most recent changes are included in the model.
Fuel prices are included as a way of approximating the marginal costs of conventional power plants, which are typically at high residual load levels the price-setting units in the merit order \citep{Thoenes2014,Sensfuss2008}.
We include the fuel prices with a lag of 48 hours to account for the fact that the day-ahead market is forward-looking and that the fuel prices are typically known in advance.
Using the fuel prices with a lag of 48 hours is a common practice in the current literature \citep{UniejewskiZiel2026, ChomonZiel2026, GhelasiZiel2026}.
The oil price is not included in the model because after testing it was found to not increase the forecasting accuracy significantly and the remaining fuel prices are adjusted for CO$_2$ emission costs, to more closely approximate the actual marginal costs of the power plants.
The workday indicator is included to capture the structural differences in the market dynamics between weekdays and weekends, where holidays are treated like weekends.
Finally, the continuous seasonality indicators are included to capture the seasonal patterns in electricity prices \citep{LuciaSchwartz2002}.

We refer to this model as the \textit{Base Model} in the following sections and build upon it to construct the LSTR model.

\subsection{Teräsvirta Test Sequence}
\label{sec:teraesvirta}

We follow the Teräsvirta test sequence that is described in \citet{Terasvirta2010}.
Now, the first test in the Teräsvirta test sequence is the linearity test, which tests whether a linear model --- our Base Model --- is sufficient to describe the relationship between the target variable and regressors, or whether a nonlinear model is needed.
Before we can apply the linearity test, we need to select possible candidates for the transition variable, which is the variable that drives the transition between regimes in the STR model.
The candidates for the transition variable that we consider are load, residual load, residual load share, solar generation, wind onshore generation, wind offshore generation, and the CO$_2$-adjusted natural gas price.
The residual load share is defined as the ratio of residual load to total load.

The linearity test is done by augmenting the linear regression model with the transition variable and its powers up to the third degree, with

\begin{equation}
      \mathbf{x}_{d,h}:= \text{all regressors of the Base Model},
\end{equation}

and then performing an F-test on the joint significance of the coefficients in the auxiliary regression

\begin{equation}\label{Equation:AuxiliaryRegression}
      p_{d,h} = \mathbf{x}_{d,h}\delta_0 + (\mathbf{x}_{d,h}\tilde z_{d,h})\delta_1
        + (\mathbf{x}_{d,h}\tilde z_{d,h}^2)\delta_2 + (\mathbf{x}_{d,h}\tilde z_{d,h}^3)\delta_3 + \varepsilon_{d,h}.
\end{equation}

The added powers of $\tilde{z}$ are a Taylor approximation of the transition function $G$.
The null hypothesis is that the linear model is sufficient, and the alternative hypothesis is that a nonlinear model is needed:

\begin{equation*}
      H_0: \delta_1 = \delta_2 = \delta_3 = 0 \quad \text{vs.} \quad H_1: \text{at least one } \delta_j \neq 0.
\end{equation*}

The test results are given in terms of the F-statistic and the p-value for each hour of the day in \Cref{Table:TeraesvirtaStep1}. %
We tested multiple training periods, varying from one year to four years, as well as multiple test windows, including the training period of the models that would be used to forecast the first day of our three test years (2023, 2024, 2025).
We are now interested in whether the null hypothesis can be rejected for any transition variable candidate, for every hour of the day, and if the results are robust across different training periods and test windows.
The transition variable candidate for which the null hypothesis is rejected consistently across all hours at the highest significance level is then selected as the transition variable for the STR model.
The results of the linearity test are two-fold: On the one hand, for all candidates, the null hypothesis is rejected for all hours at a significance level of $p<0.05$ in the four-year training window (in shorter windows, solar and in single cases load and offshore wind do not reject in some hours), which indicates that a nonlinear model is needed to describe the relationship between the target variable and regressors.
On the other hand, the candidate that yields the strongest rejection depends on the training period and test window, or to be more precise, on whether the training period includes data from the 2022 gas crisis or not.
All tests, where data from 2022 is included in the training period, show the strongest rejection of the null hypothesis is achieved by the CO$_2$-adjusted natural gas price as the transition variable candidate.
This is not surprising but problematic, as the main reason for this strong rejection seems to be the unique event of the gas crisis.
When the training period includes data from 2022, the natural gas price yields the strongest rejection of the null hypothesis, but even then, the residual load still performs better than all other candidates, except for the natural gas price.
Comparing the results across the different training periods and test windows, we conclude that the 2022 gas crisis --- which is a unique event in the market, without much information gain for the model for the following years (\Cref{Figure:GasPrice})
--- is the reason for the strong significance of the natural gas price as a transition variable candidate.
We show the test results for residual load share, too, and the significance is slightly stronger than for residual load, but due to residual load having a more direct economic interpretation, we disregard the residual load share as candidate, even though, we did not want to omit it after testing it.
Additionally when looking at the results for a shorter training window that does not include 2022, the significance of the natural gas price as a transition variable plummets, while the residual load is more stable and then actually yields the strongest rejection of all transition variable candidates.
All the while the residual load is --- apart from the natural gas price --- the transition variable that has a stronger rejection than all other remaining candidates.
Therefore, we select the residual load as the transition variable for our STR model, as it yields the most robust test results.

\begin{figure}[H]
  \begin{center}
  \normalfont\upshape\captionof{figure}{\textbf{Logistic and exponential transition functions.} Logistic functions distinguish between a low and a high regime, exponential functions distinguish between an inner and an outer regime.}\label{Figure:TransitionFunctions}
  \end{center}
  {\normalfont\upshape\color{black}
  \begin{center}
  \includegraphics[width=\linewidth]{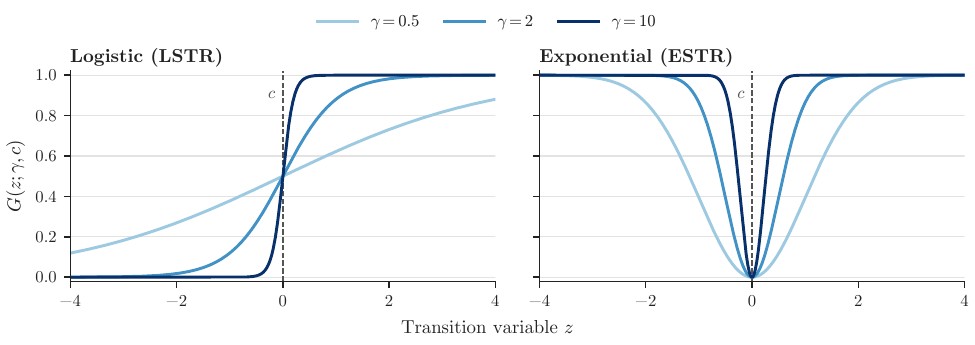}
  \end{center}
  }
  \end{figure}

The second test in the Teräsvirta test sequence is the test for the transition function, which tests whether a logistic or an exponential transition function is more appropriate for our STR model \citep{terasvirtaSpecificationEstimationEvaluation1994}.
A logistic transition function is given by the following equation:
\begin{equation}
      G^{L}(z; \gamma, c) = \frac{1}{1 + \exp(-\gamma (z - c))}.
\end{equation}
An exponential transition function is given by this equation:
\begin{equation}
      G^{E}(z; \gamma, c) = 1 - \exp(-\gamma (z-c)^2).
\end{equation}
We denote the STR model with a logistic transition function as LSTR, and the STR model with an exponential transition function as ESTR.
For both transition functions, $\gamma$ is the slope parameter, where a higher $\gamma$ leads to a steeper and faster transition, and $c$ is the location parameter, which determines the value of the transition variable at which the transition occurs.
This is illustrated in \Cref{Figure:TransitionFunctions}. The logistic and exponential transition functions differ fundamentally in their shape and resulting regime structure.
While both functions divide the data into two regimes, the logistic transition function distinguishes between a low and a high regime, while the exponential transition function distinguishes between a mean and an extreme regime.
Therefore, economically, for the transition variable residual load the logistic transition function makes more sense, as the merit order is a monotonically increasing function, per its definition, and residual load determines the position of the price-setting unit in the merit order, which can be either a low-cost unit at low residual load or a high-cost unit at high residual load.
On the other hand, the exponential transition function would combine both low-cost and high-cost units into one regime, which is for our case economically counterintuitive, as it would combine fundamentally different market conditions into one single regime.

The statistical test to determine which transition function is more appropriate for our case is done by again augmenting the Base Model with the transition variable and its powers up to the third degree, similar to before with the auxiliary regression \Cref{Equation:AuxiliaryRegression}.
This time, we test for three nested null hypotheses:

\begin{align*}
      &H_{0,3}\colon \delta_3 = 0, \quad H_{1,3}\colon \delta_3 \neq 0, \\
      &H_{0,2}\colon \delta_2 = 0 \mid \delta_3 = 0, \quad H_{1,2}\colon \delta_2 \neq 0 \mid \delta_3 = 0, \\
      &H_{0,1}\colon \delta_1 = 0 \mid \delta_2 = \delta_3 = 0, \quad H_{1,1}\colon \delta_1 \neq 0 \mid \delta_2 = \delta_3 = 0.
\end{align*}

The decision rule from \citet{terasvirtaSpecificationEstimationEvaluation1994} is simple:
If $H_{0,2}$ is rejected at the highest significance level, then an exponential transition function should be used; otherwise a logistic transition function is more appropriate.
The fact that one of the hypotheses is rejected is already given through the linearity test.
\Cref{Table:TeraesvirtaStep2} shows the results of these tests, where we decide for the logistic transition function since the linear term $H_{0,1}$ ($\delta_1=0$) is rejected at the highest significance level ($p<0.001$) for all hours of the day.
Hence, we have selected the LSTR model as the appropriate STR model for our case.

The third test in the test sequence is the test for further nonlinearity in the data, which tests whether an additional transition variable is needed to capture the remaining nonlinearity in the data.
This test was proposed by \citet{eitrheim1996testing}, and is done by first computing the gradient of the residuals with respect to all model parameters that are obtained from fitting our current LSTR model, which we denote as $\hat{\mathbf{s}}_{d,h}$, and then using this gradient as regressor in an auxiliary regression model.
We again augment this auxiliary model --- that consists of the gradient of the residuals --- with the first three powers of the candidates for the additional transition variable:
\begin{equation}
  \hat\varepsilon_{d,h} = \alpha + \hat{\mathbf{s}}_{d,h}\theta + (\mathbf{x}_{d,h}\tilde z_{d,h})\delta_1
  + (\mathbf{x}_{d,h}\tilde z_{d,h}^2)\delta_2 + (\mathbf{x}_{d,h}\tilde z_{d,h}^3)\delta_3 + v_{d,h}
\end{equation}
As candidates for the second transition variable, we consider CO$_2$-adjusted gas price, CO$_2$-adjusted coal price, solar generation, and wind onshore generation, as well as residual load, even though it is already used as the first transition variable.
The null hypothesis is that the current LSTR model is sufficient to capture the nonlinearity in the data, and the alternative hypothesis is that an additional transition is needed.
The test statistic is the LM (Lagrange Multiplier) statistic, which is compared with a $\chi^2$ distribution whose degrees of freedom equal the number of added interaction terms ($3k$ for $k$ regressors) under the null hypothesis.

The results of this test are shown in \Cref{Table:TeraesvirtaStep3}, where we can see that the null hypothesis is always rejected across all candidates (except for solar) and hours of the day at very high significance levels.
For all tests with the four-year training period, the CO$_2$-adjusted gas price yields the highest LM statistic, and even for the shorter training period, the reduction in significance is not as strong as before in the linearity test.
Even though with the shorter training window, the residual load again yields a higher significance than the CO$_2$-adjusted gas price when 2022 is not part of the training window, the significance over all test years and both training windows gives us enough evidence to conclude that the CO$_2$-adjusted gas price is the most appropriate candidate for the second transition variable.
Therefore we select it as the second transition variable for our final LSTR model.

The fourth test is similar to the second test, deciding whether a logistic or an exponential transition function is more appropriate for the second transition variable.
The results of this test are shown in \Cref{Table:TeraesvirtaZ2Shape} and tell us that the decision rule leads to the selection of a logistic transition function for CO$_2$-adjusted gas price as the second transition variable, as the quadratic term ($H_{0,2}$) is not the most strongly rejected hypothesis in any hour.

The third and fourth tests can be repeated for additional transitions, and for completeness' sake, we have tested for a third transition variable (\Cref{Table:TeraesvirtaStep5}).
Even though the results are significant for several candidates, we decided to not include a third transition, as it would have led to a more complex model with again $k+2$ additional parameters, which would have destabilized the estimation procedure as well as the results.

This concludes the Teräsvirta test sequence, which has led to the selection of residual load as the first transition variable and CO$_2$-adjusted gas price as the second transition variable, both with logistic transition functions.

\begin{table}[H]
\begin{center}
\normalfont\upshape\captionof{table}{\textbf{Linearity Test, $z_1$-Ranking.} Mean, maximum and minimum of $-\log_{10}p$ ($p$: $p$-value of the test) over the 24 delivery hours per candidate and test year; $-\log_{10}p = 1.30$, $2.00$, $3.00$ correspond to $p = 0.05$, $0.01$, $0.001$.}\label{Table:TeraesvirtaStep1}
\end{center}
{\normalfont\upshape\color{black}
\begin{center}
\small
\resizebox{\linewidth}{!}{\begin{tabular}{lccccccccc}
\toprule
 & \multicolumn{3}{c}{2023} & \multicolumn{3}{c}{2024} & \multicolumn{3}{c}{2025} \\
\cmidrule(lr){2-4}\cmidrule(lr){5-7}\cmidrule(lr){8-10}
Candidate & mean & max & min & mean & max & min & mean & max & min \\
\midrule
\multicolumn{10}{l}{\textit{Training window 1456 days}} \\
Residual load & 227.46 & 307.25 & 163.86 & 202.93 & 263.86 & 126.30 & 165.34 & 203.93 & 95.75 \\
Residual load share & 227.70 & 288.73 & 160.89 & 206.98 & 270.32 & 138.08 & 172.60 & 255.89 & 111.83 \\
Solar & 30.95 & 62.21 & 0.20 & 24.70 & 54.10 & 0.00 & 19.78 & 41.89 & 0.00 \\
CO$_2$-adj.\ gas price & \textbf{358.06} & \textbf{418.60} & \textbf{267.92} & \textbf{310.69} & \textbf{377.08} & \textbf{215.85} & \textbf{242.08} & \textbf{338.00} & \textbf{124.95} \\
Load & 50.88 & 103.29 & 9.45 & 48.73 & 92.28 & 12.64 & 38.83 & 74.51 & 9.59 \\
Wind onshore & 149.95 & 285.14 & 59.02 & 138.28 & 265.95 & 52.55 & 125.89 & 255.32 & 52.11 \\
Wind offshore & 105.24 & 197.40 & 50.08 & 96.00 & 179.63 & 48.93 & 84.77 & 165.31 & 44.70 \\
\midrule
\multicolumn{10}{l}{\textit{Training window 730 days}} \\
Residual load & 78.54 & 113.30 & 54.63 & 69.80 & 101.31 & 34.01 & \textbf{49.26} & \textbf{89.08} & \textbf{27.79} \\
Residual load share & 79.95 & 111.70 & 57.64 & 71.73 & 106.94 & 35.64 & 45.88 & 69.95 & 22.22 \\
Solar & 12.72 & 23.09 & 0.00 & 12.14 & 24.96 & 0.00 & 6.37 & 15.96 & 0.31 \\
CO$_2$-adj.\ gas price & \textbf{118.55} & \textbf{146.08} & \textbf{83.90} & \textbf{112.32} & \textbf{140.01} & \textbf{75.88} & 12.37 & 27.55 & 2.80 \\
Load & 20.96 & 36.96 & 6.93 & 22.51 & 40.79 & 9.66 & 6.70 & 17.27 & 2.97 \\
Wind onshore & 53.67 & 111.98 & 23.88 & 50.73 & 107.58 & 21.36 & 26.21 & 55.34 & 5.08 \\
Wind offshore & 37.11 & 78.37 & 19.85 & 38.98 & 78.25 & 20.10 & 12.95 & 30.45 & 1.54 \\
\bottomrule
\end{tabular}} %
\end{center}
}
\end{table}

\begin{table}[H]
\begin{center}
\normalfont\upshape\captionof{table}{\textbf{Test for Remaining nonlinearity, $z_2$-Ranking.} Mean, maximum and minimum of $-\log_{10}p$ ($p$: $p$-value of the test) per candidate over the 24 hours, per test year; $-\log_{10}p = 1.30$, $2.00$, $3.00$ correspond to $p = 0.05$, $0.01$, $0.001$.}\label{Table:TeraesvirtaStep3}
\end{center}
{\normalfont\upshape\color{black}
\begin{center}
\small
\begin{tabular}{lccccccccc}
\toprule
 & \multicolumn{3}{c}{2023} & \multicolumn{3}{c}{2024} & \multicolumn{3}{c}{2025} \\
\cmidrule(lr){2-4}\cmidrule(lr){5-7}\cmidrule(lr){8-10}
Candidate & mean & max & min & mean & max & min & mean & max & min \\
\midrule
\multicolumn{10}{l}{\textit{Training window 1456 days}} \\
Residual load & 22.57 & 70.82 & 2.02 & 22.83 & 70.55 & 2.70 & 23.99 & 63.48 & 3.90 \\
CO$_2$-adj.\ gas price & \textbf{117.32} & \textbf{144.96} & \textbf{92.69} & \textbf{107.01} & \textbf{135.04} & \textbf{84.59} & \textbf{88.69} & \textbf{123.27} & \textbf{68.05} \\
CO$_2$-adj.\ coal price & 117.01 & 142.38 & 91.70 & 98.49 & 123.73 & 73.58 & 83.26 & 114.42 & 62.44 \\
Solar & 63.46 & 95.55 & 0.13 & 51.33 & 94.92 & 0.00 & 38.99 & 69.52 & 0.01 \\
Wind onshore & 50.11 & 73.98 & 28.40 & 47.50 & 66.54 & 25.13 & 38.70 & 61.83 & 25.35 \\
\midrule
\multicolumn{10}{l}{\textit{Training window 730 days}} \\
Residual load & 9.98 & 29.67 & 1.76 & 9.81 & 34.42 & 0.68 & \textbf{24.84} & \textbf{70.23} & \textbf{3.23} \\
CO$_2$-adj.\ gas price & 40.23 & \textbf{50.42} & 30.74 & \textbf{42.44} & \textbf{49.71} & 28.65 & 18.06 & 61.62 & 2.61 \\
CO$_2$-adj.\ coal price & \textbf{40.94} & 49.93 & \textbf{32.95} & 40.09 & 48.57 & \textbf{29.21} & 16.25 & 55.92 & 3.11 \\
Solar & 22.86 & 39.92 & 0.00 & 21.47 & 39.33 & 0.00 & 15.98 & 56.80 & 0.42 \\
Wind onshore & 18.56 & 32.14 & 9.53 & 17.60 & 22.62 & 9.79 & 13.76 & 57.48 & 2.29 \\
\bottomrule
\end{tabular} %
\end{center}
}
\end{table}

\subsection{To the Nested Model}
\label{sec:additive-nested}

The resulting model after the Teräsvirta test sequence is an additive LSTR model with two transition variables, where the first transition is driven by the residual load and the second transition is driven by the CO$_2$-adjusted natural gas price:

\begin{equation}
      p_{d,h} = \mathbf{x}_{d,h}\beta_0 + G_1(z_{1,d,h})\,\mathbf{x}_{d,h}\beta_1 + G_2(z_{2,d})\,\mathbf{x}_{d,h}\beta_2 + \varepsilon_{d,h}
\end{equation}

\Cref{Table:RegimesAdditive} shows the resulting regimes:

\begin{table}[H]
\begin{center}
\normalfont\upshape\captionof{table}{\textbf{The four regimes of the additive model.}}\label{Table:RegimesAdditive}
\end{center}
{\normalfont\upshape\color{black}
\begin{center}
    \small
    \begin{tabular}{clccl}
    \toprule
    \# & Regime & $G_1$ & $G_2$ & Interpretation \\
    \midrule
    1 & Low RL, Low Gas   & $\approx 0$ & $\approx 0$ & Renewables dominate \\
    2 & Low RL, High Gas  & $\approx 0$ & $\approx 1$ & Gas costly, but not price-setting \\
    3 & High RL, Low Gas  & $\approx 1$ & $\approx 0$ & Conventional plants marginal \\
    4 & High RL, High Gas & $\approx 1$ & $\approx 1$ & Gas plants price-setting \\
    \bottomrule
    \end{tabular}
\end{center}
}
\end{table}

When we look at the economic interpretation of these regimes, and their interpretations in the merit order (\Cref{Figure:StylizedMeritOrder}), we see that regime 2 is economically implausible.
At low residual load, our position in the merit order should be below the gas plants, and they are therefore not price-setting and their marginal price has no impact on the resulting market price.
Thus, we can conclude that, from a market perspective, regime 2 should be equivalent to regime 1.
Hence, we adapt our model to a nested structure, where we can only move into the fuel-cost-stress regime when we already are in a high-residual load regime.
We do this by multiplying $G_1(z_1)$ onto $G_2(z_2)$, which results in the following final model:

\begin{equation*}
      p_{d,h} = \mathbf{x}_{d,h}\beta_0 + G_1(z_{1,d,h})\,\mathbf{x}_{d,h}\beta_1
        + G_2(z_{2,d})\,G_1(z_{1,d,h})\,\mathbf{x}_{d,h}\beta_2 + \varepsilon_{d,h},
\end{equation*}
with the three resulting regimes shown in \Cref{Table:Regimes}.

\section{Estimation}
\label{sec:estimation}

With the final model specified, we now turn to the estimation of the model parameters, to be able to use the model for forecasting electricity prices.
We estimate a separate model for each hour of the day, which allows us to capture the different market dynamics that occur at different times of the day.
The training window for the estimation is set to four years and is rolled forward, such that the last day of the training window is always the day before the day that we want to forecast.
In our application, we therefore estimate 24 models per day for every day in our test period, i.e.\ the years 2023, 2024 and 2025, which results in a total of $26301$ models (the number is odd due to daylight saving time changes).
This section describes the parameter estimation procedure for one single model that forecasts one single hour of the day that we are currently interested in.

The estimation of the model is done in four steps.
These steps are a result of comprehensive testing and analysis of the model.
During these steps, we make use of the fact that our nonlinear model reduces to a linear model when the parameters for our two transition functions are fixed \citep{vanDijk2002}.
All continuous regressors and transition variables are normalized to have zero mean and unit variance over the training window, except for $z_2$, which is normalized over the last 365 days of the training window.
Of course, every step only uses information and observations from the training data.

First, we perform a grid search to find the best starting values for the parameters of the transition functions $(\gamma_1,c_1,\gamma_2,c_2)$ \citep{vanDijk2002}.
The grid search is done over a predefined grid of values for each parameter: $\gamma_1, \gamma_2 \in \{0.5, 1, 1.5, 2, 3, 5, 10\}$ and the possible values for $c_1, c_2$ are the percentiles of the respective transition variable $z_1$ and $z_2$,
where we use percentiles $\{5, 15, 25, 35, 50, 65, 75, 85, 95\}$ for $c_1$ and $\{5, 15, 25, 35, 50, 65, 75, 85, 93, 97\}$ for $c_2$, which gives $7\cdot 9\cdot 7\cdot 10=4410$ grid points per fit.
The grid for $c_2$ reaches slightly further into the upper tail (93rd and 97th instead of the 95th percentile) because the distribution of the CO$_2$-adjusted natural gas price is right-skewed.
For each point in the grid, we fit the model using ordinary least squares (OLS) to estimate the $\beta$ parameters.
We choose the best grid point based on the minimal sum of squared residuals from the OLS fit.

In the second step in our parameter optimization we choose a half-life parameter for a recency weight.
This is done because it may be favorable for the model to rely more on recent observations and weigh observations that lie far in the past lower.
The weight $w$ is calculated by $w=0.5^{\frac{\text{age}}{\tau}}$, where age is measured in days and $\tau$ is the half-life parameter chosen from the set $\mathcal{T}:=\{\infty, 730, 365, 180, 90, 60, 30\}$.
By holding out the last 56 days of our training window we can train a helper model on the remaining 1400 days of the window for each day and $\tau\in \mathcal{T}$ via weighted least squares and then choose $\tau$ such that the mean absolute error on the 56 days is minimized.
In case of a tie between multiple $\tau$ we choose the larger one.

Thirdly, we use the fixed parameters for the transition functions and the fixed $\tau$ in a new estimation of the regression coefficients $\beta$.
As we want our model to be accurate especially in the moderate price hours, we do not use least squares in this optimization but rather the Huber loss with $\kappa = 1.345\cdot\hat\sigma$, with robust scattering $\hat\sigma = 1.4826\cdot\text{median}\bigl(\lvert r_{d,h}-\text{median}(r)\rvert\bigr)$, which penalizes small errors like least squares and bigger errors linearly \citep{Huber1964,HuberRonchetti2009,HollandWelsch1977}.
Here, $r_{d,h}$ are the residuals of the model fits of step two.

The last step optimizes the transition parameters $\gamma$ and $c$ away from the optimal grid point, to find the optimum closest to our grid point.
Changing $\gamma$ and $c$ changes the optimality of the rest of the coefficients.
Therefore, we optimize the $\gamma$, $c$, and$\beta$ simultaneously via the L-BFGS-B method \citep{Byrd1995}.

This concludes the estimation procedure.
These steps are repeated for each of the $26301$ models that we estimate for our three test years.

\section{Results}
\label{sec:results}
In this section, we present the results of our analysis. First, we evaluate the forecast accuracy of our final model against several benchmarks.
Then, we analyze the estimated parameters and regimes of the model regarding their economic interpretation.
Finally, we discuss the implications and limitations of our findings, as well as potential avenues for future research.

\subsection{Forecast Accuracy}

The forecast accuracy of the nested LSTR model is evaluated on the three test years 2023, 2024, and 2025.
We compare the performance of our model against these benchmark models, for which more detailed information can be found in the appendix:
\begin{itemize}
      \item Naive model: A simple benchmark that uses the prices from the previous day or previous week, depending on the weekday (\ref{app:bench-naive}).
      \item ARX model: An autoregressive model using fundamental market variables as well as price lags (\ref{app:bench-arx}).
      \item LSTR (no regimes) model: The same model as our proposed LSTR model, but without any transitions.
      \item LEAR model: A sophisticated linear regression model proposed as a benchmark in \citet{LagoWeron2021} (\ref{app:bench-lear}).
      \item LEAR-F model: An extension of the LEAR model that incorporates fuel prices as additional variables, such that it has the fuel price information that the LSTR model also has (\ref{app:bench-lear-f}).
      \item DNN model: A deep neural network model proposed as a benchmark in \citet{LagoWeron2021} (\ref{app:bench-dnn}).
\end{itemize}

To measure the forecast accuracy, we use two common metrics: the mean absolute error (MAE) and the root mean square error (RMSE), given by
\begin{equation}\label{Equation:MAE}
    \text{MAE} = \frac{1}{N} \sum_{(d,h)} \lvert p_{d,h} - \hat p_{d,h}\rvert, \quad
    \text{RMSE} = \sqrt{\frac{1}{N} \sum_{(d,h)} (p_{d,h} - \hat p_{d,h})^2},
\end{equation}
where $p_{d,h}$ is the actual price, $\hat{p}_{d,h}$ is the predicted price, and $N$ is the number of observations.
\Cref{Table:ForecastAccuracy} shows the MAE and RMSE of all models over the three test years, as well as the mean over the three years.
The best-performing model is highlighted in bold, the second best in italics.
We performed a multivariate variant, i.e.\ daily-aggregated version, of the Diebold-Mariano test proposed in \citet{ZielWeron2018} for each benchmark against our proposed LSTR model to assess whether the better forecast error actually corresponds to a statistically significant improvement.
The significance levels are indicated by stars in the table ($^{***}$ 0.1\,\%, $^{**}$ 1\,\%, $^{*}$ 5\,\%).

  \begin{table}[H]
  \begin{center}
  \normalfont\upshape\captionof{table}{\textbf{Forecast accuracy results.} Bold numbers indicate the best performance in each column, italics the second best. Stars indicate statistical significance of Diebold-Mariano tests. The LSTR model scores within $1.44$ MAE points of the best benchmark in all three test years.}
  \label{Table:ForecastAccuracy}
  \end{center}
  {\normalfont\upshape\color{black}
  \begin{center}
  \small
  \resizebox{\linewidth}{!}{\begin{tabular}{lcccccccc}
\toprule
 & \multicolumn{2}{c}{2023} & \multicolumn{2}{c}{2024} & \multicolumn{2}{c}{2025} & \multicolumn{2}{c}{Mean} \\
\cmidrule(lr){2-3}\cmidrule(lr){4-5}\cmidrule(lr){6-7}\cmidrule(lr){8-9}
Model & MAE & RMSE & MAE & RMSE & MAE & RMSE & MAE & RMSE \\
\midrule
\textbf{LSTR} & \textit{12.56} & \textbf{18.66} & 12.57 & 27.79 & 12.83 & 20.59 & 12.65 & 22.35 \\
LSTR (no regimes) & 17.25$^{***}$ & 23.59$^{***}$ & 14.05$^{***}$ & 28.90$^{**}$ & 13.70$^{***}$ & 21.30 & 15.00 & 24.60 \\
Naive & 28.61$^{***}$ & 43.36$^{***}$ & 27.29$^{***}$ & 43.27$^{***}$ & 27.47$^{***}$ & 43.10$^{***}$ & 27.79 & 43.24 \\
ARX & 16.94$^{***}$ & 23.44$^{***}$ & 16.41$^{***}$ & 28.81 & 16.23$^{***}$ & 23.65$^{***}$ & 16.53 & 25.30 \\
LEAR & 13.18 & 19.91 & \textit{11.90}$^{*}$ & \textbf{25.55}$^{**}$ & 11.91$^{***}$ & \textit{19.49}$^{*}$ & 12.33 & \textit{21.65} \\
LEAR-F & 12.89 & 19.58 & \textbf{11.77}$^{**}$ & \textit{25.73}$^{**}$ & \textit{11.79}$^{***}$ & \textbf{19.45}$^{*}$ & \textit{12.15} & \textbf{21.59} \\
DNN & \textbf{12.39} & \textit{18.74} & 12.07 & 26.66 & \textbf{11.39}$^{***}$ & 20.20 & \textbf{11.95} & 21.87 \\
\bottomrule
\end{tabular}}
  \end{center}
  }
  \end{table}

A third important metric of a model's forecast accuracy, especially for comparing the performance to other models on other datasets or other markets, is the relative mean absolute error (rMAE) \citep{LagoWeron2021}.
This dimensionless error metric is calculated as one model's MAE divided by the MAE of the weekly naive model (Naive$_{d-7}$, \ref{app:bench-naive-week}), i.e., the naive model that always takes the price from the previous week.
\begin{equation*}
      \text{rMAE} = \frac{\text{MAE}_{\text{model}}}{\text{MAE}_{\text{Naive}_{d-7}}}.
\end{equation*}
\Cref{Table:ForecastErrorRelativeToNaive} shows the rMAE of all tested models (Naive$_{d-7}$ = 1; below 1 = better than Naive$_{d-7}$), again for all three test years.

  \begin{table}[H]
  \begin{center}
  \normalfont\upshape\captionof{table}{\textbf{Forecast error relative to Naive$_{d-7}$.}}\label{Table:ForecastErrorRelativeToNaive}
  \end{center}
  {\normalfont\upshape\color{black}
  \begin{center}
  \small
  \begin{tabular}{lcccc}
\toprule
 & \multicolumn{4}{c}{rMAE} \\
\cmidrule(lr){2-5}
Model & 2023 & 2024 & 2025 & 2023--2025 \\
\midrule
\textbf{LSTR} & \cellcolor[RGB]{159,197,244}\textit{0.383} & \cellcolor[RGB]{153,194,243}0.388 & \cellcolor[RGB]{148,191,242}0.393 & \cellcolor[RGB]{156,196,244}0.386 \\
LSTR (no regimes) & \cellcolor[RGB]{33,98,178}\textcolor{white}{0.526} & \cellcolor[RGB]{100,162,235}0.434 & \cellcolor[RGB]{117,172,237}0.419 & \cellcolor[RGB]{72,144,231}0.457 \\
Naive & \cellcolor[RGB]{13,54,107}\textcolor{white}{0.872} & \cellcolor[RGB]{13,54,107}\textcolor{white}{0.842} & \cellcolor[RGB]{13,54,107}\textcolor{white}{0.841} & \cellcolor[RGB]{13,54,107}\textcolor{white}{0.847} \\
ARX & \cellcolor[RGB]{36,104,188}\textcolor{white}{0.516} & \cellcolor[RGB]{40,110,196}\textcolor{white}{0.507} & \cellcolor[RGB]{45,117,205}\textcolor{white}{0.497} & \cellcolor[RGB]{41,112,199}\textcolor{white}{0.504} \\
LEAR & \cellcolor[RGB]{138,185,241}0.402 & \cellcolor[RGB]{176,208,247}\textit{0.367} & \cellcolor[RGB]{178,210,247}0.364 & \cellcolor[RGB]{166,202,245}0.376 \\
LEAR-F & \cellcolor[RGB]{148,191,242}0.393 & \cellcolor[RGB]{181,211,247}\textbf{0.363} & \cellcolor[RGB]{183,212,248}\textit{0.361} & \cellcolor[RGB]{173,206,246}\textit{0.370} \\
DNN & \cellcolor[RGB]{164,201,245}\textbf{0.378} & \cellcolor[RGB]{170,204,246}0.373 & \cellcolor[RGB]{196,221,250}\textbf{0.349} & \cellcolor[RGB]{180,210,247}\textbf{0.364} \\
\bottomrule
\end{tabular}
  \end{center}
  }
  \end{table}

\begin{figure}[H]
  \begin{center}
  \normalfont\upshape\captionof{figure}{\textbf{MAE per delivery hour of all models.} Our model performs similarly to the strongest benchmarks and off-peak hours are easier to forecast.}\label{Figure:HourlyMAE} %
  \end{center}
  {\normalfont\upshape\color{black}
  \begin{center}
  \includegraphics[width=\linewidth]{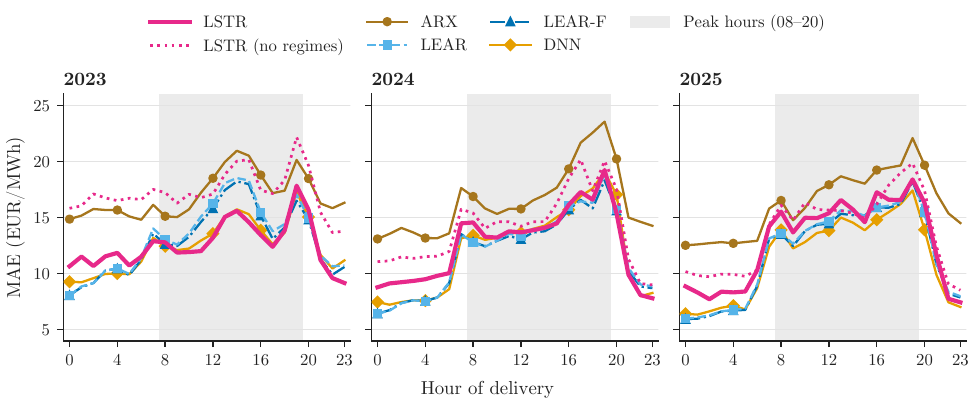}
  \end{center}
  }
  \end{figure}

Regarding the performance of our model over the hours of the day (\Cref{Figure:HourlyMAE}), we observe that the LSTR model performs better in off-peak hours, similar to the benchmarks, only losing out in the first hours of the day to the strongest benchmarks, LEAR and DNN.
Actually, the shape of the MAE of the LSTR over the hours of the day is quite similar overall to that of the LEAR and especially the DNN.
Interestingly, over the years, the MAE shape becomes more pronounced, with the peak hours getting more difficult to forecast for all compared models, while the off-peak hour errors get smaller, thus increasing the difference in error between peak and off-peak hours.
This is likely due to the fact that solar infeed makes peak hours more volatile in generation \citep{Cludius2014} and therefore also in prices, while off-peak hours have a more stable relationship between generation and demand.
It may be of interest to look into this further, by using different models for peak and off-peak hours.

Noticeably, our proposed model competes well against the two strongest benchmarks, the LEAR-F and the DNN, beating the LEAR-F in 2023 in MAE and both in RMSE, while both models best ours in terms of accuracy in 2024 and 2025.
Still, measured over all three test years, our model scores at most $0.7$ MAE points worse than the best benchmark, while being $15.14$ MAE points better than the Naive model.
Therefore, we claim that our model is competitive compared to the state of the art benchmarks in EPF.
The comparison against the LSTR model without regimes, i.e.\ without any transitions, shows that the nonlinearity of our model and the added regime structure indeed improve the forecast accuracy.
In our results, this improvement is statistically significant in all three test years, improving the accuracy by 27.2\% in 2023, 10.5\% in 2024 and 6.4\% in 2025, as measured by the MAE.
Thus, we conclude that the information of fundamental market variables expresses nonlinearities, and is at least partially contained in the regimes, which are therefore relevant for the forecast accuracy.

\subsection{Regime Analysis}
\label{sec:results-regime}

The core of our proposed model is the regime structure, which exhibits additional information about the market.
This section presents the results of the regime analysis, and our conclusions regarding the economic interpretation of the estimated parameters and regimes.
Before we start our analysis, we need to define when a data point is considered to be in a certain regime, as our model is a smooth transition model, and therefore the data points mostly lie in between the regimes.
We define a data point to be in the base regime if the estimated transition function $G_1 \leq 0.5$ for that data point, in the quantity-stress regime if $G_1 > 0.5$ and $G_1G_2\leq 0.5$, and in the fuel-cost-stress regime if $G_1\cdot G_2 > 0.5$.

\begin{figure}[H]
  \begin{center}
  \normalfont\upshape\captionof{figure}{\textbf{Regime map.} The fuel-cost-stress regime is not dominant in any hour in the test years.}\label{Figure:RegimeMap}
  \end{center}
  {\normalfont\upshape\color{black}
  \begin{center}
  \includegraphics[width=\linewidth]{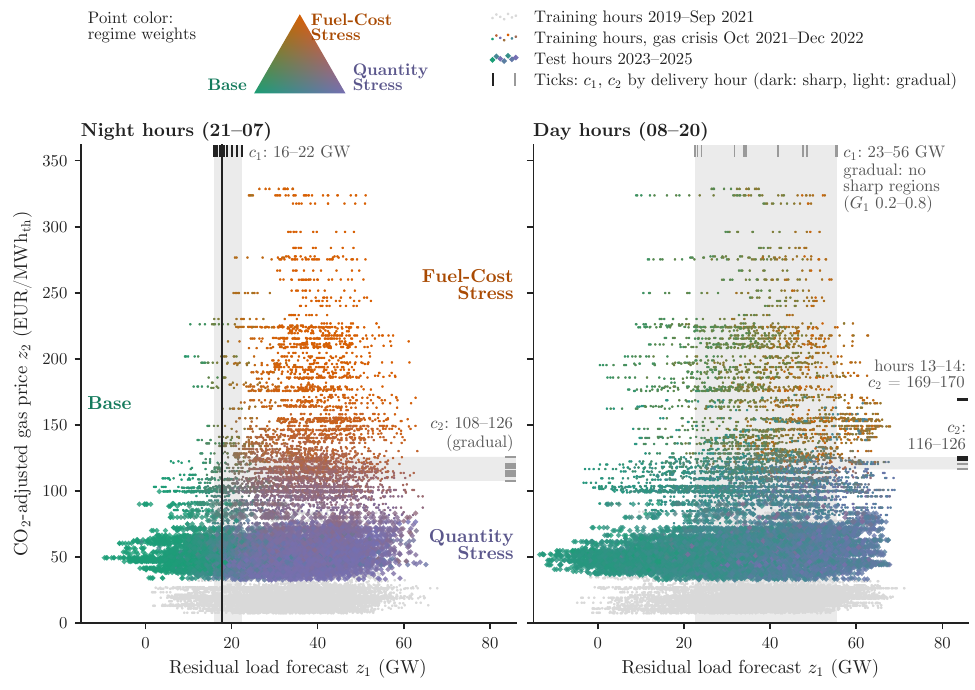}
  \end{center}
  }
  \end{figure}

We start this analysis, by looking at the distribution of the regimes over our test years.
\Cref{Figure:RegimeMap} shows all test and training hours in the plane of the two transition variables $z_1$ and $z_2$ similar to \Cref{Figure:GasClouds}.
The figure is split into night and day hours, as the transition functions and their estimated parameters behave differently over the hours of the day.
In the night hours, the location parameters, $c_1$ and $c_2$, are close to each other, while in the day hours, they are less concentrated.
Also, the slope parameters $\gamma_1$ and $\gamma_2$ are indicated by the ticks of $c_1$ and $c_2$ being black for high values in $\gamma$, i.e.\ a steep transition function, and gray for low values in $\gamma$, i.e.\ a flat transition function.
Thus, the regimes are separated more clearly in the night hours than in the day hours.
The points are small dots in gray for the training hours up to September 2021, and colored dots for the training hours from October 2021 to December 2022.
The observations from the test hours are shown as colored diamonds.
We colored the points according to the values of the data point's regime weights.
We chose to differentiate between the two training periods because of the impact of the gas crisis in 2022, which perturbed the market and the distribution of our training data.
The figure shows the three clouds of points, corresponding to the time periods of data points that we established in our discussion of \Cref{Figure:GasClouds}.
Economically, the figure shows that before the gas crisis, the gas price was very low and quite stable with low variance, while during the gas crisis, the gas price was consistently far higher than before, but also more volatile with many extreme price outliers.
Our test time interval, 2023 to 2025, behaves again more like the pre-crisis period, with lower volatility in the price and a lower price level than during the gas crisis, while still being higher than the price level pre-crisis.

As our model uses the past four years as training data, the gas crisis is always included in the training data for all test years.
This is important to note, as the estimated value of $c_2$ is therefore always influenced by the very high gas prices during the crisis, which leads to values of $c_2$ that are never reached in the test years, and therefore to the finding that in our test years, the fuel-cost-stress regime is never attained.
Hence, we can only analyze the base and quantity-stress regimes in our test years.
In the test years, the distribution of the regimes is almost stable at around $40\%$ base regime and $60\%$ quantity-stress regime, as can be seen in \Cref{Table:RegimeShares}.

  \begin{table}[H]
  \begin{center}
  \normalfont\upshape\captionof{table}{\textbf{Share of test hours by dominant regime (in \%).}}\label{Table:RegimeShares}
  \end{center}
  {\normalfont\upshape\color{black}
  \begin{center}
  \small
  \begin{tabular}{lrrr}
\toprule
Dominant regime & 2023 & 2024 & 2025 \\
\midrule
Base & 38.6 & 42.2 & 40.4 \\
Quantity Stress & 61.4 & 57.8 & 59.6 \\
\bottomrule
\end{tabular}
  \end{center}
  }
  \end{table}

\begin{figure}[H]
  \begin{center}
  \normalfont\upshape\captionof{figure}{\textbf{Price responses to input changes.} Load and renewable marginal effects are strongest in the base regime and during the night, fuel cost effects are stronger in the quantity-stress regime and during the day.}\label{Figure:RegimeResponse}
  \end{center}
  {\normalfont\upshape\color{black}
  \begin{center}
  \includegraphics[width=\linewidth]{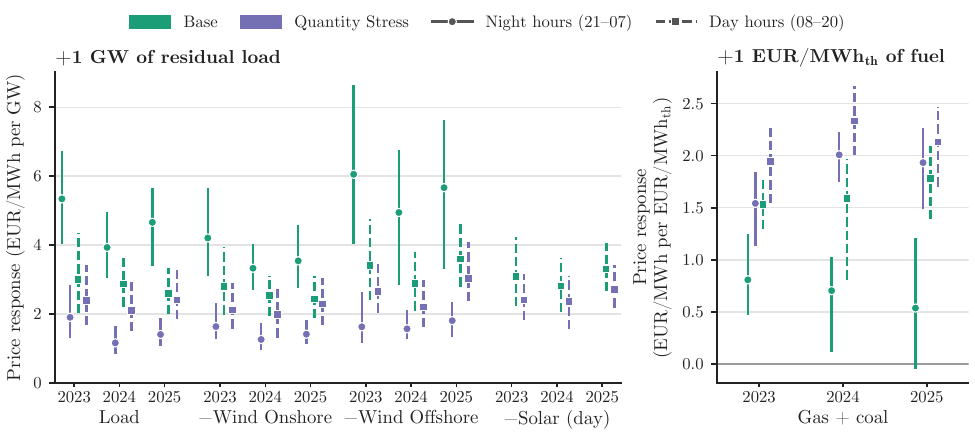}
  \end{center}
  }
  \end{figure}

We want to learn more about how the fundamental market variables influence the price formation, and how the regimes change their impact.
A simple question to ask in that regard is how the price reacts to a change in specific variables.
To calculate the reaction of the target variable to a change in a specific regression variable in a nonlinear regression model, we use the partial derivative of the regression function with respect to that variable \citep{Greene2018}.
The regression function is given by \Cref{Equation:FinalLSTRRegressionFunction}.
Our model indicates that the price depends on quantity and fuel costs especially, which leads us to analyze the marginal effect of quantity and fuel costs in \Cref{Figure:RegimeResponse}.
Here we show the marginal effect of the components of the residual load, i.e.\ load, wind (offshore and onshore) and solar, as well as the combined marginal effect of the gas price and the coal price.
The derivative is calculated for each hour of the test years, and the resulting values build the boxplots in \Cref{Figure:RegimeResponse}.
For the left panel, the quantity effect, the partial derivatives are given by
\begin{equation}\label{Equation:MarginalEffectQuantity}
  \frac{\partial p_{d,h}}{\partial (\xi_q x_q)}
  = \frac{\xi_q}{\sigma_q} \bigl( \beta_{0,q} + G_1\,\beta_{1,q} + G_1 G_2\,\beta_{2,q} \bigr)
  + \frac{\gamma_1}{\sigma_{z_1}}\, G_1 (1 - G_1) \bigl( \mathbf{x}_{d,h}\beta_1 + G_2\,\mathbf{x}_{d,h}\beta_2 \bigr),
\end{equation}
where $q\in \{\text{Load}, \text{Wind Offshore}, \text{Wind Onshore}, \text{Solar}\}$, $\xi_q=1$ if $q=$ Load, and $\xi_q=-1$ otherwise.
The partial derivative for the right panel, displaying the fuel cost effect, is given by
\begin{equation}\label{Equation:MarginalEffectFuel}
  \frac{\partial p_{d,h}}{\partial x_{\text{fuelprice}}}
  = \sum_{f \in \{\text{gas},\,\text{coal}\}} \frac{1}{\sigma_f}\bigl( \beta_{0,f} + G_1\,\beta_{1,f} + G_1 G_2\,\beta_{2,f} \bigr)
  + \frac{\gamma_2}{\sigma_{z_2}}\, G_1\, G_2 (1 - G_2)\, \mathbf{x}_{d,h}\beta_2.
\end{equation}
Here, $x_{\text{fuelprice}}$ is an auxiliary variable, where a change in $x_{\text{fuelprice}}$ is equivalent to the same change in both the gas and coal price, and $\sigma_q, \sigma_f, \sigma_{z_1}, \sigma_{z_2}$ are the standard deviations of the respective variables over the training window (for $z_2$ the last 365 days) before their normalization.

The effects of the residual load components are quite similar, being positive for both: increased load and decreased renewable generation, as expected (remember that we look at the negative of the renewable generation).
Of course, for solar, we can only analyze the day hours, as there is no solar generation at night.
Offshore wind is especially strong in the base regime, which is an effect that we do not investigate further in this paper, but could be an interesting topic for future research.
The effects of the residual load components are stronger in the base regime than in the quantity-stress regime, with a higher difference between the regimes in the night hours than in the day hours.
The first finding points toward the merit order being steeper in the parts of the curve attained in the base regime and at night than in the parts attained in the quantity-stress regime and during the day.
The second finding is due to the transition function $G_1$ being steeper, i.e.\ having a higher $\gamma_1$, in the night hours than in the day hours, which we already saw before in \Cref{Figure:RegimeMap}.

The effect of increased fuel prices on the electricity price is also positive, as one would expect.
We can interpret the calculated value as some sort of heat rate.
Interestingly, while the shape of the boxplots is similar through the test years, the effects are stronger in the quantity-stress regime and during the day hours.
Therefore, they showexactly the opposite effect strength compared to the effects of the residual load components.
This is also expected because in the quantity-stress regime, conventional power plants are more likely to be marginal and thus the fuel price increase is directly impacting the marginal price of the marginal generators.

One additional piece of information that we can gather from this figure is the close similarity of the effects of the components of residual load also in the value of the effects, even though they are completely separate regressors in the model.
\Cref{Table:RLChannelRatio} shows the factors of the components against the load.
This gives us additional evidence that we in fact can use the residual load as a single variable, instead of its four components, which we will do in the next part, while keeping in mind the impact of the components.

  \begin{table}[H]
  \begin{center}
  \normalfont\upshape\captionof{table}{\textbf{Total price response to +1 GW of each channel relative to load}. The shown values are the median impacts for each group of hours, with the brackets showing the 25th and 75th percentiles.}\label{Table:RLChannelRatio}
  \end{center}
  {\normalfont\upshape\color{black}
  \begin{center}
  \small
  \begin{tabular}{lllll}
\toprule
 &  & -Solar / Load & -Wind Onshore / Load & -Wind Offshore / Load \\
hours & regime &  &  &  \\
\midrule
\multirow[t]{2}{*}{with solar} & Base & 1.09 [0.99, 1.21] & 0.92 [0.85, 0.96] & 1.19 [1.07, 1.28] \\
 & Quantity Stress & 1.07 [0.87, 1.28] & 0.82 [0.68, 1.00] & 1.13 [1.00, 1.38] \\
\cline{1-5}
\multirow[t]{2}{*}{without solar} & Base & -- & 0.82 [0.76, 0.89] & 1.17 [1.01, 1.43] \\
 & Quantity Stress & -- & 0.91 [0.85, 1.17] & 1.20 [0.94, 1.45] \\
\cline{1-5}
\bottomrule
\end{tabular}
  \end{center}
  }
  \end{table}

Next, we want to go a step further and use our model's results to derive an implied merit order curve, as well as possible, from the estimated parameters and regimes.
What we do is to build an estimated merit order curve for each hour of the day, and then check whether they agree on shape and price level, and if we can derive a single curve.

\subsubsection*{The Implied Merit Order}
\label{sec:results-merit-order}

\begin{figure}[H]
  \begin{center}
  \normalfont\upshape\captionof{figure}{\textbf{Schematic merit order and the implied curve.} The implied curve represents the relationship between the price and the residual load.}\label{Figure:MeritOrderSchematic}
  \end{center}
  {\normalfont\upshape\color{black}
  \begin{center}
  \includegraphics[width=\linewidth]{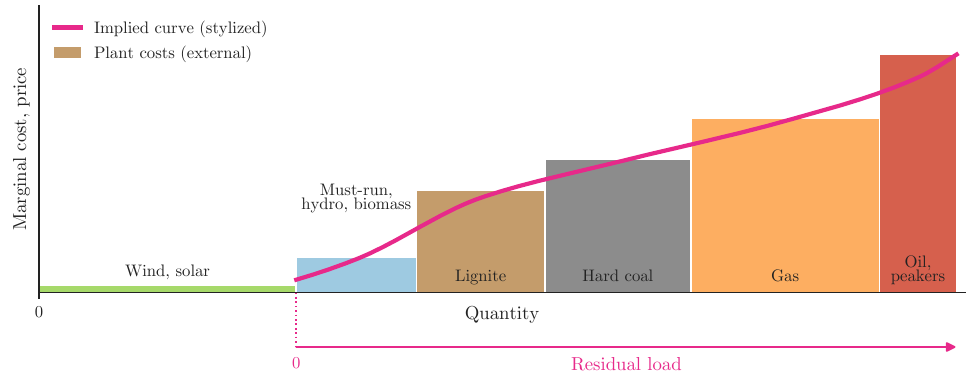}
  \end{center}
  }
  \end{figure}

We cannot observe the merit order directly because we do not have information on any power plants or bids in our model.
Still it is possible to derive an implied merit order from the estimated parameters and regimes of our model.
This implied merit order is a representation of a price function of the residual load.
\Cref{Figure:MeritOrderSchematic} shows a similar schematic of the merit order as \Cref{Figure:StylizedMeritOrder}, as well as which part of the merit order we want to represent with our implied merit order.
So in this part, we want to analyze the part of the merit order that is relevant to market situations with positive residual load.

\begin{figure}[H]
  \begin{center}
  \normalfont\upshape\captionof{figure}{\textbf{Implied merit order curves.} The hourly curves show very similar shapes, especially in the core.}\label{Figure:HourlyCurves}
  \end{center}
  {\normalfont\upshape\color{black}
  \begin{center}
  \includegraphics[width=\linewidth]{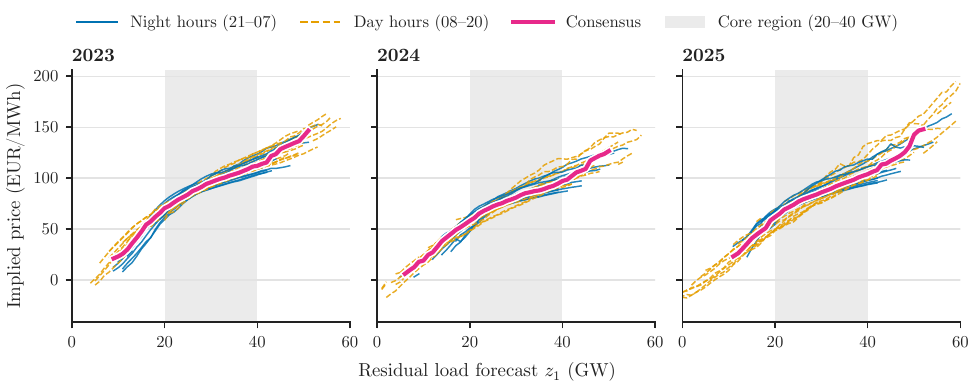}
  \end{center}
  }
  \end{figure}

\begin{figure}[H]
  \begin{center}
  \normalfont\upshape\captionof{figure}{\textbf{Consensus curve with fuel prices shifted.} Higher fuel costs correspond to steeper implied merit order curves.}\label{Figure:ConsensusFuelShift}
  \end{center}
  {\normalfont\upshape\color{black}
  \begin{center}
  \includegraphics[width=\linewidth]{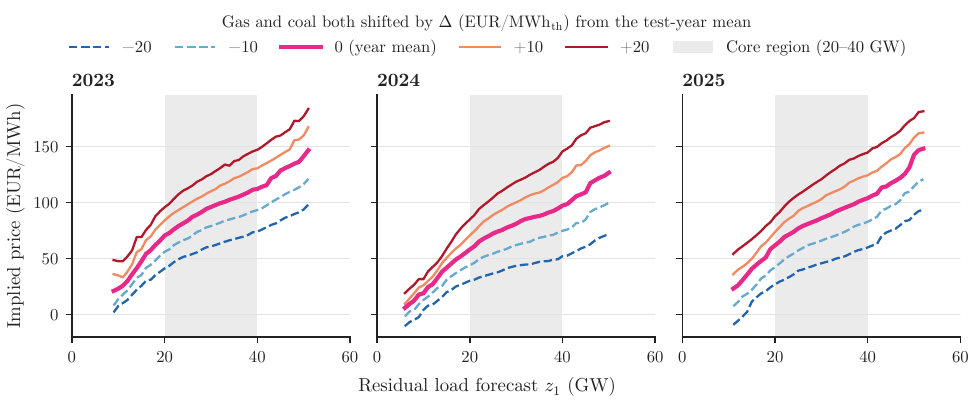}
  \end{center}
  }
  \end{figure}

The derived curves in \Cref{Figure:HourlyCurves} show the relationship between the residual load and the price, for each hour of the day, for all three test years.
We derive the curve of one delivery hour by using all the estimated fits for that hour in a single test year, which gives us 365 (366 for 2024) sets of parameters and regimes.
Then, we calculate the 5th and 95th percentiles of all forecasted residual load values for that hour in that year, and, to avoid outliers and have a more robust foundation for the curve, we define the range of the curve as the interval between these percentiles.
This is why the curves may not cover the whole range of residual load.
Afterwards, all fits are evaluated on the whole range of the curve with a step size of 1 GW.
For the other inputs, we use $\text{workday}=1$, for season the mean in the training window, which is generally close to zero (thus we can ignore the seasonality terms here), and for solar, wind, $\Delta_1$RL, $\Delta_2$RL, and load, we use the mean of those observations, where the forecasted residual load RL $\in[r-2\,\text{GW}, r+2\,\text{GW}]$, with $r$ being the current residual load point on the curve.
We fix the fuel prices at the year's mean, this of course is a simplification, but it allows us to analyze the shape and level of the curves.
Later, in \Cref{Figure:ConsensusFuelShift}, we will analyze the effect of differing fuel prices on the implied merit order.

The evaluations of the fits give us 365 (366 for 2024) curves for each hour, which then are aggregated to a single curve for each hour by using the median value at each grid point.
These are the curves shown in \Cref{Figure:HourlyCurves}.
The additional fat curve is the consensus curve for each year.
This curve is the median value of all hourly curves at each grid point if that grid point is covered by at least eight of the 24 hourly curves.

Therefore, the only input that is not fixed in the consensus curve is the residual load.

\begin{figure}[H]
  \begin{center}
  \normalfont\upshape\captionof{figure}{\textbf{Implied merit order curves net of the hour premium.} Without the hour premium, the curves are more similar in shape.}\label{Figure:HourlyCurvesShape}
  \end{center}
  {\normalfont\upshape\color{black}
  \begin{center}
  \includegraphics[width=\linewidth]{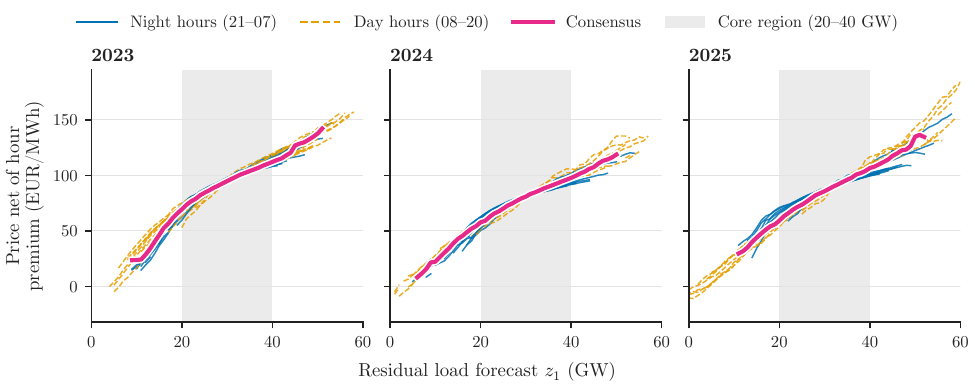}
  \end{center}
  }
  \end{figure}

The core in this and the next two figures spans the range of residual load from 20 GW to 40 GW, which contains around 50\% of all observations in every test year.
The curves shown have a very similar shape, especially in the core, while the curves differ in the tails.
With \Cref{Figure:HourlyCurvesShape}, we show that the curves really only differ in their price level, pointing toward some sort of hour premium.
By simply subtracting the mean difference of the hourly curves from the consensus, the hourly curves collapse into the consensus curve.
In the core, this collapse is almost perfect, while in the tails, there remain some differences, which could be due to the fact that for the tails, there are fewer observations.

The consensus curve is a representation of the implied merit order, showing the relationship between the residual load and the price, with other inputs fixed at their mean values.
What we can see is that the implied merit order is not linear.
It is steeper at lower residual load values, and flattens at higher values.
With the tails not being covered by all hourly curves, the observation that the implied merit order steepens at even higher residual load values again is not as robust, but is sensible from an economic point of view, with very expensive power plants becoming marginal at these residual load levels.

Now, what happens if we vary the fuel prices for the consensus curves?
\Cref{Figure:ConsensusFuelShift} shows the consensus curves for the test years as reference.
Then, we shift the fuel prices up and down by 10 EUR/MWh$_{\text{th}}$ and 20 EUR/MWh$_{\text{th}}$, and compute the resulting consensus curves for these fuel price levels in the same way as before.
We see the effect that we already saw in \Cref{Figure:RegimeResponse}.
The impact of the fuel prices on the electricity price is positive, and the effect is stronger at higher residual load levels, which is also economically sensible, as at higher residual load, the conventional generators are more likely to be marginal.
The curves therefore become steeper with higher fuel prices.
In future work, it could be interesting to build a more detailed forecasting model out of the implied merit order curves.

\section{Conclusion}
\label{sec:conclusion}
This section concludes this paper.
We summarize the main findings of our results and analysis, and discuss the limitations and implications of our work, as well as potential avenues for future research.
The model we propose in this paper is a LSTR model with two transitions, which allows us to capture the nonlinearities in the electricity price formation connected to the interactions with residual load and fuel prices.
The employed statistical framework decides whether to add a transition and which transition variable and transition function to use.
We make two modeling decisions: first, to limit the model to two transitions, and second, to use a nested transition structure, which eliminates one of the four regimes, due to its economic equivalence with another regime.
The resulting model is a three-regime model, with the base regime at low residual load, the quantity-stress regime at high residual load, and the fuel-cost-stress regime at high residual load and high gas prices.
We estimate the model on four years of training data, on a rolling training window, and forecast the three test years 2023, 2024, and 2025, and compare the forecast accuracy to several benchmarks, including a DNN and a LEAR model, which are key benchmarks in the literature.

Our proposed LSTR model shows competitive forecast accuracy compared to these state-of-the-art benchmark models.
We find that the regime structure is relevant for the forecast accuracy, as the LSTR model without regimes performs significantly worse than our proposed model.
While the model only relies on fundamental market variables, it competes well against the DNN and LEAR models, which can also use past prices as regressors, which help to quickly adapt to strong structural market changes.
Our model has to learn these structural changes solely from the market fundamentals.
The added value that our model provides is the interpretability of the estimated parameters and regimes, which allows us to derive an implied merit order curve and analyze price reactions to changes in market variables.

The interpretability of the model is a key advantage, but it of course also has its limitations.
While we cannot interpret single coefficients but only the combined effect in the regimes, we can still derive meaningful insights from the model, like the price response to changes in load or renewable generation, or fuel prices.
Also, gas and coal prices cannot be viewed separately here, as they are strongly correlated, and the model does not have enough information to separate their effects.
Therefore, we can only analyze the combined effect of changes in the fuel prices as a whole, which still provides meaningful information about the price formation.

In our three test years, the fuel-cost-stress regime is never attained, as the estimated transition parameter $c_2$ is always higher than the realized gas prices and the nested model structure further makes it harder to reach the fuel-cost-stress regime.
This is due to the gas crisis in 2022 contained in the training data, and leads to a de facto two-regime model in our test years, with the base and quantity-stress regimes being relevant and robustly estimated.

In our model construction, we also made some decisions that limit the model's flexibility.
We decided against a third transition, even though we have significant test results for a third transition (\Cref{app:thirdtransition}) because it would have increased the complexity of the model and the estimation process, increasing the number of coefficients even further.

The limitations also include that we forecasted only the DE-LU bidding zone without adding any information on cross-border flows, which are definitely relevant for the price formation in the European electricity market.
For the last quarter of 2025, the market granularity changed from 60-minute to 15-minute intervals, which we did not account for in our model, as the training data is still completely in 60-minute intervals.

What do these results mean for the participants and stakeholders of the electricity market?
The results of our model can be used to improve the decision-making of market participants, by providing not only accurate forecasts, but also insights into the value of additional renewable generation, or in our case, the price increase due to less renewable generation.
We can distinguish the effects based on the market situation, i.e.\ the regime, as well as the time of the day.
We show that the price responds more strongly to changes in the market fundamentals in the quantity-stress regime, and during the day hours.
All of this information is of course somewhat abstract, but can be incorporated into the decision-making of market participants, especially policymakers, by providing them with a better understanding of the market and its price formation dynamics.

This is the first completely market fundamental approach in applying a LSTR model to EPF.
We made multiple decisions that if made differently, could lead to different results or to different avenues of research.
The model can be extended with additional transitions, or with a different transition structure, which could lead to different regimes and new insights into the market dynamics.
Surely, the model can be applied to other markets, where the different market structure could change the results and interpretations.
One could add additional information to the model, like cross-border flows or production capacities, or change the estimation procedure.

\section*{Data and Code availability}
Most of the used data is freely available at the following sources: \url{https://transparency.entsoe.eu}, \url{https://data.ecb.europa.eu/data/datasets/EXR}.
This includes the electricity day-ahead prices for the DE-LU bidding zone, the day-ahead forecasts for load, wind and solar generation, as well as the currency exchange rates for EUR/USD.
The fuel prices for gas and coal, and the CO$_2$ emission allowance prices are sourced from LSEG at \url{https://www.lseg.com/en/data-analytics}, and not freely available.

The code used to generate the results and figures in this paper is available at \url{https://doi.org/10.5281/zenodo.25506523}.

\section*{Declaration of generative AI and AI-assisted technologies in the manuscript preparation process}
\label{sec:ai-declaration}
During the preparation of this work, the authors used Anthropic Claude Code in order to assist with literature research and code writing.
After using this tool, the authors reviewed and edited the content as needed and take full responsibility for the content of the published article.

\section*{Acknowledgments}
\label{sec:acknowledgments}
We gratefully acknowledge Jonathan Berrisch and the Chair of Data Science in Energy and Environment (University of Duisburg-Essen) for maintaining and providing access to their structured ENTSO-E database.

Funding: This work was supported by the German Research Foundation (DFG) [RTG 2865/1 - 492988838].

\appendix
\section{Benchmark Models: Specification and Estimation}
\label{app:benchmarks}

\subsection{Naive}
\label{app:bench-naive}\label{app:bench-naive-week}

The naive model uses for hour $h$ of day $d$ the price of the same hour $h$ of day $d-1$ if $d$ and $d-1$ are weekdays, and the price of the same hour $h$ of day $d-7$ if one of $d$ or $d-1$ is a weekend day \citep{LagoWeron2021}:

\begin{equation}
      p_{d,h}^{\text{Naive}} = \begin{cases}
        p_{d-1,h} & \text{if } d \text{ and } d-1 \text{ are weekdays}, \\
        p_{d-7,h} & \text{if } d \text{ or } d-1 \text{ is a weekend day}.
      \end{cases}
\end{equation}

In the results section, we use the weekly version of the naive model, Naive$_{d-7}$, which uses for $(h,d)$ the price in $(h,d-7)$, to compute the rMAE:
\begin{equation}
      p_{d,h}^{\text{Naive}_{d-7}} = p_{d-7,h}.
\end{equation}

\subsection{ARX}
\label{app:bench-arx}

The ARX model is an autoregressive linear model with relevant market fundamentals but mainly with price lags as regressors.
This type of model is widely used in the literature \citep{Misiorek2006, ZielWeron2018}, and we use the specification given in \citet{GhelasiZiel2026}:

\begin{equation}
\begin{aligned}
        p_{d,h}^{\text{ARX}} &= \beta_{\text{const}}
        + \underbrace{\sum_{i=1}^{14} \beta_{\text{lag},i} \text{Price}_{d-i,h}}_{\text{Autoregressive effects}}
        + \underbrace{\beta_{\max} \max(\text{Price}_{d-1,\cdot}) + \beta_{\min} \min(\text{Price}_{d-1,\cdot})}_{\text{nonlinear: min/max of yesterday}} \\
        &\quad + \underbrace{\beta_{\text{last}} \text{Price}_{d-1,23}}_{\text{Cross-period}}
        + \underbrace{\beta_{\text{load}} \text{LoadDA}_{d,h} + \beta_{\text{res}} \text{RESDA}_{d,h}}_{\text{DA forecasts}} \\
        &\quad + \underbrace{\beta_{\text{gas}} \text{Gas}_{d-2} + \beta_{\text{coal}} \text{Coal}_{d-2} + \beta_{\text{oil}} \text{Oil}_{d-2} + \beta_{\text{CO2}} \text{CO$_2$}_{d-2}}_{\text{Fuel prices}} \\
        &\quad + \underbrace{\sum_{i=1}^{7} \beta_{\text{DoW},i} \text{WeekDay}^{(i)}(d)}_{\text{Weekly seasonality}}
        + \underbrace{\sum_{i=1}^{4} \beta_{\text{SoY},i} \text{Season}^{(i)}(d,h)}_{\text{Annual seasonality}}
        + \varepsilon_{d,h}.
\end{aligned}
\end{equation}
We used this model in an ensemble with different training window lengths of $56$, $84$, $1092$ and $1456$ days, and averaged the resulting forecasts to produce the final forecast.

\subsection{LEAR and LEAR-F}
\label{app:bench-lear}\label{app:bench-lear-f}

The LEAR model is a lasso estimated autoregressive model that was first proposed by \citet{Uniejewski2016} and positioned as a strong linear benchmark in EPF by \citet{LagoWeron2021}.
We use the specification given in \citet{LagoWeron2021}, who also provide a Python implementation of the model in their package \texttt{epftoolbox} \citep{epftoolbox}, which we used as a blueprint in our implementation.
Our implementation reproduces the published results on the data of \citet{LagoWeron2021} with an $1.1\%$ reduction in the MAE.
Very generally, the LEAR model is a linear regression model with a large number of regressors: price lags for $d-1$, $d-2$, $d-3$, and $d-7$; load, renewable (wind+solar as one time series) generation forecasts for $d$, $d-1$, and $d-7$; weekday indicators.
In estimation, the lasso penalty is used to select the most relevant regressors and shrink the coefficients of the less relevant regressors to zero.
Afterwards, an ensemble as mean of models with different training windows (56, 84, 1092 and 1456 days) is used to produce the final forecast.
For a detailed description of the model, we refer to \citet{LagoWeron2021} and the references therein.
The LEAR-F model is our variant of the LEAR model that uses the same regressors as the LEAR model only with the addition of the CO$_2$-adjusted gas and coal prices of $d-2$ as possible regressors.

\subsection{DNN}
\label{app:bench-dnn}

The DNN model that we use as benchmark was in this specification constructed by \citet{Lago2018} and proposed as a benchmark for the EPF literature by \citet{LagoWeron2021}.
It is also included in the \texttt{epftoolbox} package \citep{epftoolbox}, but we use our own implementation of the model, which is based on PyTorch instead of Keras.
Still, the model structure is the same, with it being a multivariate MLP with up to two hidden layers.
Similar to our usage of the LEAR-F model, we include the CO$_2$-adjusted gas and coal prices of $d-2$ as additional inputs to the model, which are not included in the original specification of \citet{LagoWeron2021}.
Our implementation, but without the added inputs, reproduces the published results on the data of \citet{LagoWeron2021} with a $4.0\%$ increase in the MAE.
For additional information on the model structure and the hyperparameter optimization, we refer to \citet{Lago2018} and \citet{LagoWeron2021}.

\subsection{Calculating \texorpdfstring{CO$_2$}{CO2} emission price adjusted fuel prices}
\label{app:co2adj}

For the gas price we start with a time series giving us the price in euro per megawatt-hour.
Therefore, the only thing we have to add is the price of the CO$_2$ emissions needed to burn one megawatt-hour of natural gas.
We use the default CO$_2$ emission factors for combustion given in the 2006 IPCC Guidelines \citep{change20062006}.%
The default CO$_2$ emission factor for natural gas is $56100$ kg/TJ, which corresponds to $0.202$ ton/MWh$_{\text{th}}$.
Therefore, we calculate
\begin{equation}
      \text{GasAdj}_{d} = \text{Gas}_{d} + 0.202 \cdot \text{CO}_{2,d}.
\end{equation}

The coal price we use is given in USD per ton.
Here, we use the reference series of the ECB to convert USD to euro first \citep{ECBEURUSD}, and then convert the series to price per megawatt hour by multiplying by the heat factor of $6000 \frac{\text{kcal}}{\text{kg}}$ ($=6.978\,\text{MWh}_{\text{th}}/\text{t}$) \citep{HeatFactorCoal}.
To the resulting time series, we add the emission part, similar to the procedure with the gas price series.
The default CO$_2$ emission factor for (other) bituminous coal is $94600 \frac{\text{kg}}{\text{TJ}}$, which corresponds to coal power plants emitting $0.341$ tons CO$_2$ per used thermal megawatt hour.
Thus, we have for the adjusted time series
\begin{equation}
      \text{CoalAdj}_d = \frac{\text{Coal}_d}{\text{EUR\_USD}_d \cdot 6.978} + 0.341 \cdot \text{CO}_{2,d}.
\end{equation}

\section{Additional Results}
\label{app:teraesvirta}

\begin{table}[H]
\begin{center}
\normalfont\upshape\captionof{table}{\textbf{Test for the transition function of $z_1$ (residual load), training window 1456 days.} Number of hours (out of 24) in which each hypothesis is rejected at the 5\,\% (*), 1\,\% (**) and 0.1\,\% (***) level (cumulative), and mean $-\log_{10}p$ ($p$: $p$-value of the test) over the 24 hours, per test year (bold = strongest value per column).}\label{Table:TeraesvirtaStep2}
\end{center}
{\normalfont\upshape\color{black}
\begin{center}
\small
\resizebox{\linewidth}{!}{\begin{tabular}{lcccccccccccc}
\toprule
 & \multicolumn{4}{c}{2023} & \multicolumn{4}{c}{2024} & \multicolumn{4}{c}{2025} \\
\cmidrule(lr){2-5}\cmidrule(lr){6-9}\cmidrule(lr){10-13}
Hypothesis & n(*) & n(**) & n(***) & mean $-\log_{10}p$ & n(*) & n(**) & n(***) & mean $-\log_{10}p$ & n(*) & n(**) & n(***) & mean $-\log_{10}p$ \\
\midrule
$H_{0,3}\colon \delta_3=0$ (cubic) & 20/24 & 18/24 & 14/24 & 3.98 & 20/24 & 19/24 & 16/24 & 4.08 & 22/24 & 21/24 & 19/24 & 7.01 \\
$H_{0,2}\colon \delta_2=0\,|\,\delta_3=0$ (quadratic) & \textbf{24/24} & \textbf{24/24} & \textbf{24/24} & 15.69 & \textbf{24/24} & \textbf{24/24} & \textbf{24/24} & 18.56 & \textbf{24/24} & \textbf{24/24} & \textbf{24/24} & 21.74 \\
$H_{0,1}\colon \delta_1=0\,|\,\delta_2=\delta_3=0$ (linear) & \textbf{24/24} & \textbf{24/24} & \textbf{24/24} & \textbf{219.47} & \textbf{24/24} & \textbf{24/24} & \textbf{24/24} & \textbf{191.09} & \textbf{24/24} & \textbf{24/24} & \textbf{24/24} & \textbf{145.30} \\
\bottomrule
\end{tabular}} %
\end{center}
}
\end{table}

\begin{table}[H]
\begin{center}
\normalfont\upshape\captionof{table}{\textbf{Test for the transition function of $z_2$ (CO$_2$-adjusted gas price), given the first transition in $z_1$ (residual load), training window 1456 days.} Number of hours (out of 24) in which each hypothesis is rejected at the 5\,\% (*), 1\,\% (**) and 0.1\,\% (***) level (cumulative), and mean $-\log_{10}p$ ($p$: $p$-value of the test) over the 24 hours, per test year (bold = strongest value per column).}\label{Table:TeraesvirtaZ2Shape}
\end{center}
{\normalfont\upshape\color{black}
\begin{center}
\small
\resizebox{\linewidth}{!}{\begin{tabular}{lcccccccccccc}
\toprule
 & \multicolumn{4}{c}{2023} & \multicolumn{4}{c}{2024} & \multicolumn{4}{c}{2025} \\
\cmidrule(lr){2-5}\cmidrule(lr){6-9}\cmidrule(lr){10-13}
Hypothesis & n(*) & n(**) & n(***) & mean $-\log_{10}p$ & n(*) & n(**) & n(***) & mean $-\log_{10}p$ & n(*) & n(**) & n(***) & mean $-\log_{10}p$ \\
\midrule
$H_{0,3}\colon \delta_3=0$ (cubic) & \textbf{24/24} & \textbf{24/24} & \textbf{24/24} & 15.30 & \textbf{24/24} & \textbf{24/24} & \textbf{24/24} & 18.00 & \textbf{24/24} & \textbf{24/24} & 21/24 & 8.81 \\
$H_{0,2}\colon \delta_2=0\,|\,\delta_3=0$ (quadratic) & \textbf{24/24} & \textbf{24/24} & \textbf{24/24} & 29.71 & \textbf{24/24} & \textbf{24/24} & \textbf{24/24} & 23.58 & \textbf{24/24} & \textbf{24/24} & \textbf{24/24} & 20.17 \\
$H_{0,1}\colon \delta_1=0\,|\,\delta_2=\delta_3=0$ (linear) & \textbf{24/24} & \textbf{24/24} & \textbf{24/24} & \textbf{102.77} & \textbf{24/24} & \textbf{24/24} & \textbf{24/24} & \textbf{90.06} & \textbf{24/24} & \textbf{24/24} & \textbf{24/24} & \textbf{81.34} \\
\bottomrule
\end{tabular}} %
\end{center}
}
\end{table}

\begin{table}[H]
\begin{center}
\normalfont\upshape\captionof{table}{\textbf{Test for a third transition, training window 1456 days.} Mean, maximum and minimum of $-\log_{10}p$ ($p$: $p$-value of the test) over the 24 delivery hours per candidate and test year; $-\log_{10}p = 1.30$, $2.00$, $3.00$ correspond to $p = 0.05$, $0.01$, $0.001$.}\label{Table:TeraesvirtaStep5}\label{app:thirdtransition}
\end{center}
{\normalfont\upshape\color{black}
\begin{center}
\small
\begin{tabular}{lccccccccc}
\toprule
 & \multicolumn{3}{c}{2023} & \multicolumn{3}{c}{2024} & \multicolumn{3}{c}{2025} \\
\cmidrule(lr){2-4}\cmidrule(lr){5-7}\cmidrule(lr){8-10}
Candidate & mean & max & min & mean & max & min & mean & max & min \\
\midrule
Residual load & 12.99 & 47.88 & 3.51 & 13.94 & 53.06 & 2.91 & 21.29 & \textbf{61.17} & 3.89 \\
CO$_2$-adj.\ coal price & \textbf{43.42} & \textbf{63.18} & \textbf{22.25} & \textbf{34.65} & \textbf{54.77} & \textbf{14.90} & \textbf{32.77} & 57.61 & \textbf{13.86} \\
Solar & 21.82 & 42.09 & 0.01 & 17.07 & 36.14 & 0.00 & 14.53 & 31.82 & 0.04 \\
Wind onshore & 8.67 & 14.45 & 3.61 & 8.84 & 18.19 & 2.99 & 10.22 & 19.13 & 3.53 \\
\bottomrule
\end{tabular} %
\end{center}
}
\end{table}

\clearpage
\bibliographystyle{plainnat}
\bibliography{PaperBiblioWIP}

\typeout{get arXiv to do 4 passes: Label(s) may have changed. Rerun}
\end{document}